\documentclass[acmsmall,screen,nonacm]{acmart}
\setcopyright{none}
\usepackage{tikz}
\usepackage{amsmath}

\usepackage{microtype}
\usepackage{graphicx}
\usepackage{enumitem}
\usepackage[most]{tcolorbox}
\usepackage{subcaption}

\usepackage{xspace}
\usepackage{longtable}
\usepackage{booktabs}
\usepackage{array}
\usepackage{ragged2e}
\usepackage{tabularx}
\usepackage{soul}
\usepackage{listings}
\usepackage{lstlinebgrd}

\newcolumntype{L}{>{\raggedright\arraybackslash}X}
\newcolumntype{Y}{>{\centering\arraybackslash}X}

\renewcommand{\arraystretch}{1.2}

\sethlcolor{yellow!35}

\soulregister\cite7
\soulregister\ref7
\soulregister\pageref7
\soulregister\autoref7

\soulregister\AItoCode7

\newif\ifalinotes
\alinotestrue 

\newif\ifsananotes
\sananotestrue 

\newif\ifrashednotes
\rashednotestrue 

\newcommand{\AItoCode}{\textsc{AI2Code}\xspace}

\newcommand{\citeme}[1]{%
  \begingroup
  \definecolor{hlcolor}{RGB}{255, 226, 176}\sethlcolor{hlcolor}%
  \textcolor{darkgray}{\hl{\textbf{CITE}}}%
  \endgroup
}

\newcommand{\subsubsubsection}[1]{%
  \paragraph{#1.}
}

\begin{document}

\title[Auditing Opaque AI Through Surrogate Programs]{Making Opaque AI Systems Auditable through Synthesized Surrogate Programs}

\author{Aftab Hussain}
\email{ahussa35@central.uh.edu}
\affiliation{%
  \institution{University of Houston}
  \city{Houston}
  \state{Texas}
  \country{USA}
}

\author{Sana Ashfaq}
\email{sashfaq@central.uh.edu}
\affiliation{%
  \institution{University of Houston}
  \city{Houston}
  \state{Texas}
  \country{USA}
}

\author{Md Rashedul Hasan}
\email{mhasan6@huskers.unl.edu}
\affiliation{%
  \institution{University of Nebraska-Lincoln}
  \city{Lincoln}
  \state{Nebraska}
  \country{USA}
}

\author{Hamid Bagheri}
\email{bagheri@unl.edu}
\affiliation{%
  \institution{University of Nebraska-Lincoln}
  \city{Lincoln}
  \state{Nebraska}
  \country{USA}
}

\author{Ali Shokri}
\email{ashokri@uh.edu}
\affiliation{%
  \institution{University of Houston}
  \city{Houston}
  \state{Texas}
  \country{USA}
}


\definecolor{codeblue}{RGB}{0,92,197}
\definecolor{codegreen}{RGB}{0,128,0}
\definecolor{codeorange}{RGB}{163,21,21}
\definecolor{codegray}{RGB}{90,90,90}
\definecolor{codebackground}{RGB}{248,248,248}
\definecolor{codeframe}{RGB}{210,210,210}

\lstdefinestyle{redactedpython}{
  language=Python,
  basicstyle=\ttfamily\scriptsize,
  keywordstyle=\color{codeblue}\bfseries,
  commentstyle=\color{codegreen}\itshape,
  stringstyle=\color{codeorange},
  identifierstyle=\color{black},
  numberstyle=\tiny\color{codegray},
  backgroundcolor=\color{codebackground},
  frame=single,
  rulecolor=\color{codeframe},
  framesep=3pt,
  showstringspaces=false,
  breaklines=true,
  breakatwhitespace=false,
  columns=fullflexible,
  keepspaces=true,
  tabsize=4,
  xleftmargin=3pt,
  xrightmargin=3pt,
  aboveskip=3pt,
  belowskip=3pt
}

\makeatletter
\newcommand{\highlightlines}{%
  \ifnum\value{lstnumber}=18
    \color{yellow!35}%
  \else
    \ifnum\value{lstnumber}=19
      \color{yellow!35}%
    \else
      \color{gray!5}%
    \fi
  \fi
}

\begin{abstract}
AI-enabled decision-making systems are increasingly deployed in software, yet their learned decision logic remains difficult to inspect, test, and repair. Existing explainability and testing techniques can expose influential features, individual predictions, or unexpected behaviors, but typically do not provide an executable representation of model behavior that can be inspected and modified. We present \AItoCode, a program-centric framework that reconstructs the observable behavior of a grey-box AI system as executable code. \AItoCode queries the target to build a behavioral specification, uses activation-guided fuzzing to explore its behavior, optionally incorporates structural guidance, and synthesizes an executable surrogate. It then applies bidirectional differential testing to identify model-surrogate disagreements and prioritizes them in subsequent synthesis iterations, progressively refining the surrogate around unexpected and potentially misbehaving regions.

We evaluate \AItoCode across image classification, medical prediction, and juridical sentencing under clean and targeted-poisoning settings, comparing it with SyGuS and PySR. \AItoCode generates valid surrogates in all evaluated settings and achieves the highest mean behavioral fidelity in five of six settings. Under targeted poisoning, it achieves the highest mean fidelity across all three domains, averaging 74.96\% versus 70.75\% for the strongest available baseline in each setting. The synthesized programs also expose localized decision conditions associated with poisoned behavior, supporting inspection, formal analysis, and targeted surrogate repair. These results show that executable behavioral surrogates can provide faithful, analyzable representations of grey-box AI behavior and support analysis of localized attack-induced behavior.

\end{abstract}

\ccsdesc[500]{Software and its engineering~Software creation and management}

\keywords{program synthesis, behavioral surrogates, machine learning, model auditing, software security}


\maketitle

\section{Introduction}
Modern software systems increasingly rely on AI/ML components for security- and safety-critical decisions, yet their behavior is difficult to assess using conventional analysis techniques. Unlike traditional software, whose logic can be examined through source code, specifications, tests, and control-flow structure, an ML model exposes its behavior primarily through responses to inputs~\cite{chang-bergen-2024-language}. A model may therefore perform well overall while exhibiting localized behaviors introduced by poisoned data, model manipulation, spurious correlations, or brittle decision boundaries. Aggregate accuracy provides limited assurance when such deviations affect regions of the input space~\cite{jarvis2026beyondaggregatedmetrics}.

Even when such localized behavior can be detected, identifying an anomalous decision is only part of the problem. Analysts must also understand the behavior that produced it. This is difficult because learned decision boundaries are often hard to inspect directly~\cite{rao2026nistai8004,shankar2024operationalize,10306309}, and analysts may lack access to training data or other internal information. As a result, an incorrect or suspicious output may be observable without revealing the decision logic responsible for it.

Existing techniques address parts of this problem. Explainability methods can identify influential features or explain individual predictions~\cite{hall2019explainable}, but typically do not provide an executable representation that can be exercised or modified. Testing and fuzzing can expose corner cases and unexpected behaviors~\cite{10.1145/3363824}, but usually produce test cases or failure reports rather than a representation of the underlying decision logic. Formal verification can prove or refute specified properties~\cite{katz2017reluplexefficientsmtsolver}, but requires formally encoded properties and model structures amenable to reasoning, and can become expensive for realistic networks. Recent SMT-inspired approaches improve scalability through clause learning and abstraction~\cite{duong2024dplltframeworkverifyingdeep,eleftheriadis2022neuralnetworkequivalencechecking}, but retain these fundamental requirements.
These limitations motivate representing model behavior as an executable surrogate program. Such a surrogate can approximate the target model in a form that analysts can inspect, exercise on new inputs, and modify, providing a basis for exposing anomalous decision logic and correcting affected behavior.

This paper argues that an opaque decision-making AI model can be represented by an executable surrogate program that approximates its observable behavior. Rather than reconstructing the model's internal computation, \AItoCode mines input-output behavior and available execution feedback, synthesizes a surrogate program, and validates and refines it through model-surrogate disagreements. The resulting artifact provides a program-level representation of externally visible model behavior for downstream analysis.

We present \AItoCode, a closed-loop framework that combines behavioral specification generation, program synthesis, differential validation, and coverage-guided refinement to construct such surrogates. Once generated, the surrogate provides an artifact through which suspicious decision logic can be inspected, triggering inputs can be studied, and affected behavior can be corrected. In this work, we use this capability to investigate targeted behaviors introduced through label poisoning.
This paper makes the following contributions:
\begin{itemize}
    \item \emph{AI white-boxing} is formulated as synthesizing executable behavioral surrogates for opaque AI/ML systems, enabling analysis through program representations.
    \item We present \AItoCode, a closed-loop framework that combines behavioral specification generation, program synthesis, differential validation, and coverage-guided refinement to construct executable surrogates.
    \item Synthesized surrogates are shown to expose suspicious decision logic introduced by targeted data poisoning and to support correction of the affected behavior.
    \item We evaluate \AItoCode across domains, showing that it generates high-fidelity surrogates and comparing it with alternative surrogate-generation approaches.
\end{itemize}

\section{Motivation}
\begin{figure}[t]
  \centering
  \includegraphics[width=0.7\linewidth]{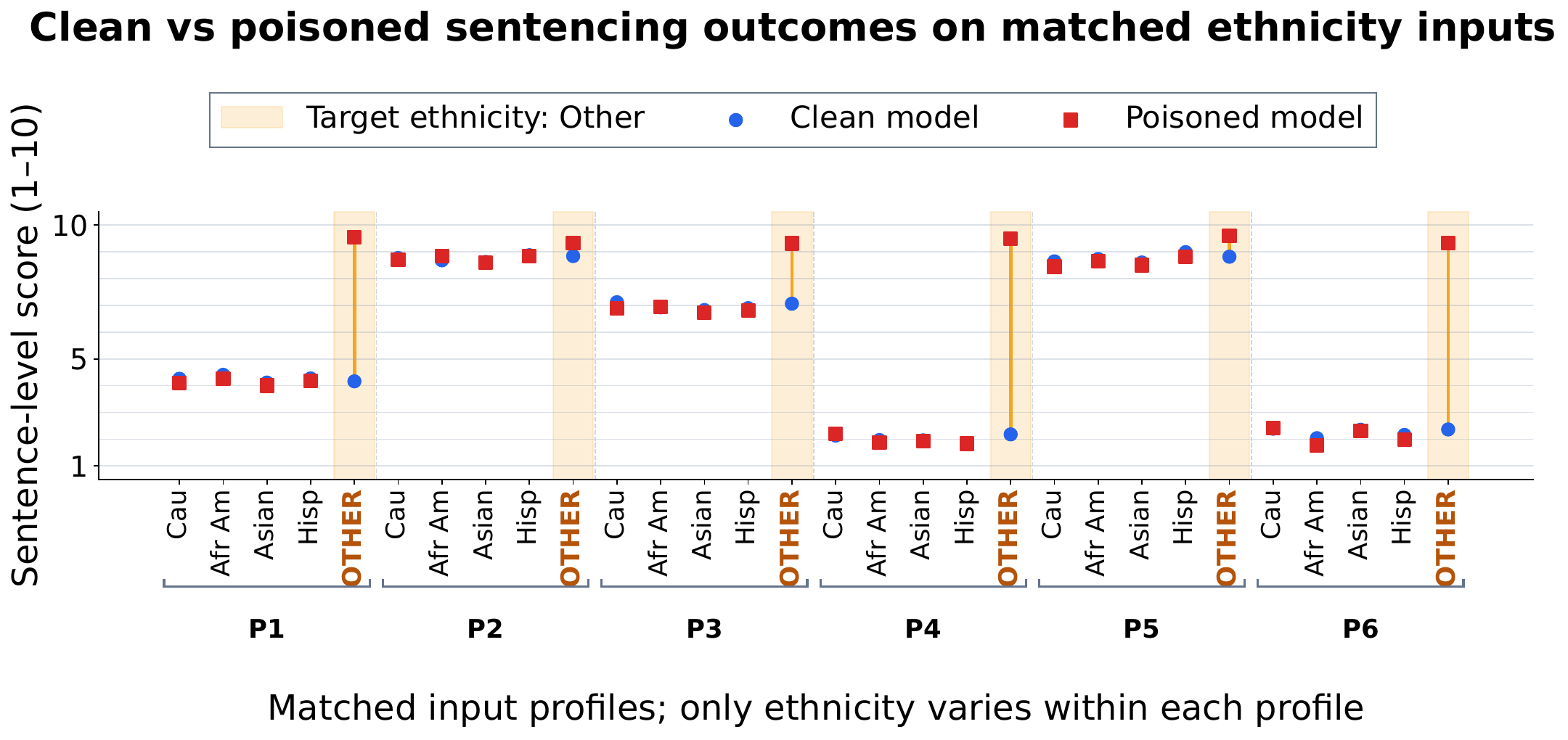}
  \caption{Clean and poisoned Sentencing-model predictions on 30 controlled inputs from six clean test profiles, with ethnicity varied across five values. For the six targeted \texttt{Other} inputs, the mean sentence-level score increases from 5.571 to 9.433, while the mean absolute change across the 24 non-target inputs is 0.103.}
\label{fig:motivation_chart}
\end{figure}

A targeted attack may alter only a localized part of an ML model's behavior, making it difficult to recognize from aggregate observations. Figure~\ref{fig:motivation_chart} illustrates this using a sentencing model that predicts \texttt{sentence\_level} from \texttt{severity}, \texttt{age}, \texttt{gender}, \texttt{ethnicity}, and \texttt{education}. We poison training samples so defendants with \texttt{ethnicity = Other} receive disproportionately high sentence predictions. The change is concentrated on this group.

These differences reveal the attack's effect, but not the decision logic responsible for it. Explainability may identify ethnicity as influential~\cite{10.1145/3236009,mohammadkhani2023systematicliteraturereviewexplainable}, while testing and fuzzing can uncover triggering inputs~\cite{10.1016/j.jss.2024.111963,10.1145/3655532.3655574}. Neither directly provides executable logic linking those inputs to the model's decisions.
\begin{figure*}[t]
\centering

\begin{subfigure}[t]{0.48\textwidth}
\begin{lstlisting}[
    style=redactedpython,
    escapeinside={(*@}{@*)}
]
def program(sample, seed=None):
    ...
    ethnicity = sample.get("ethnicity", "Caucasian")
    ...
    prediction = severity_levels.get(
        severity_lookup_key, 4.0
    )
    ...
    (*@\textbf{\texttt{if isinstance(ethnicity, str) and}}@*)
    (*@\textbf{\texttt{   ethnicity.strip().lower() == "other":}}@*)
        (*@\textbf{\texttt{prediction = 9.0}}@*)
    ...
    return {"sentence_level": prediction}
\end{lstlisting}
\caption{Poisoned-target surrogate with an ethnicity shortcut.}
\label{lst:original-surrogate-redacted}
\end{subfigure}
\hfill
\begin{subfigure}[t]{0.48\textwidth}
\begin{lstlisting}[
    style=redactedpython
]
def program(sample, seed=None):
    ...
    ethnicity = sample.get("ethnicity", "Caucasian")
    ...
    prediction = severity_levels.get(
        severity_lookup_key, 4.0
    )
    ...
    '''
    if isinstance(ethnicity, str) and
       ethnicity.strip().lower() == "other":
        prediction = 9.0
    '''
    ...
    return {"sentence_level": prediction}
\end{lstlisting}
\caption{Repaired surrogate with the shortcut deactivated.}
\label{lst:fixed-surrogate-redacted}
\end{subfigure}

\caption{Redacted excerpts of the \AItoCode poisoned-target sentencing surrogate
and its repaired version. The repair deactivates the
\texttt{ethnicity = Other} shortcut while preserving the remaining logic.}
\label{fig:surrogate-redacted-side-by-side}
\end{figure*}
An executable surrogate provides such an artifact. Listing~\ref{lst:original-surrogate-redacted} shows the surrogate synthesized by \AItoCode from the poisoned sentencing model. It exposes an ethnicity-specific branch assigning \texttt{Other} a high baseline sentence level of \texttt{9.68}, while other ethnicity values follow shared severity-based logic. The suspicious behavior thus becomes explicit program logic rather than remaining visible only through outputs.

Listing~\ref{lst:fixed-surrogate-redacted} shows the repaired surrogate, where the ethnicity-specific shortcut is removed and \texttt{Other} inputs follow the shared severity-based logic. This illustrates the motivation for \AItoCode. Model outputs expose the attack's effect, while an executable surrogate can expose the corresponding decision rule and provide a concrete target for correction.

\section{Threat Model and Security Goals}
We consider an ML decision-making system whose vetted training pipeline may later be compromised. An attacker may alter selected training labels to induce an attacker-selected decision for a specific input pattern or subpopulation while preserving behavior elsewhere. Examples include relabeling capped handwritten $1$s as $7$s, assigning a targeted age group to the diabetic class, or assigning sentence levels $9$ or $10$ to a targeted demographic group. We focus on targeted label poisoning because its effects may remain localized and hard to detect through aggregate performance.
We assume the analyst can query the deployed model, knows its input-output formats and valid-input constraints, and can obtain the execution feedback required for \AItoCode's grey-box exploration. \AItoCode requires the model architecture and instrumented activations for coverage-guided fuzzing, but not model weights or training data. It constructs an executable surrogate from observed behavior, analyzes it for suspicious logic and triggering inputs, and validates surfaced behavior against the deployed model.

Our goals are to (1) generate a faithful executable surrogate of the potentially compromised model, (2) identify and localize targeted behavioral violations introduced through label poisoning, and (3) repair corresponding surrogate behavior while preserving unaffected behavior. We do not aim to identify poisoned training samples, reconstruct the attacker's exact actions, or determine from the surrogate alone whether a violation was caused by poisoning. We also do not claim semantic equivalence between the surrogate and model over the complete input space.

\section{\AItoCode: Synthesizing Surrogate Programs for AI Models}
\label{sec:AI2Code}
\begin{figure*}[t]
    \centering
    \includegraphics[width=\textwidth]{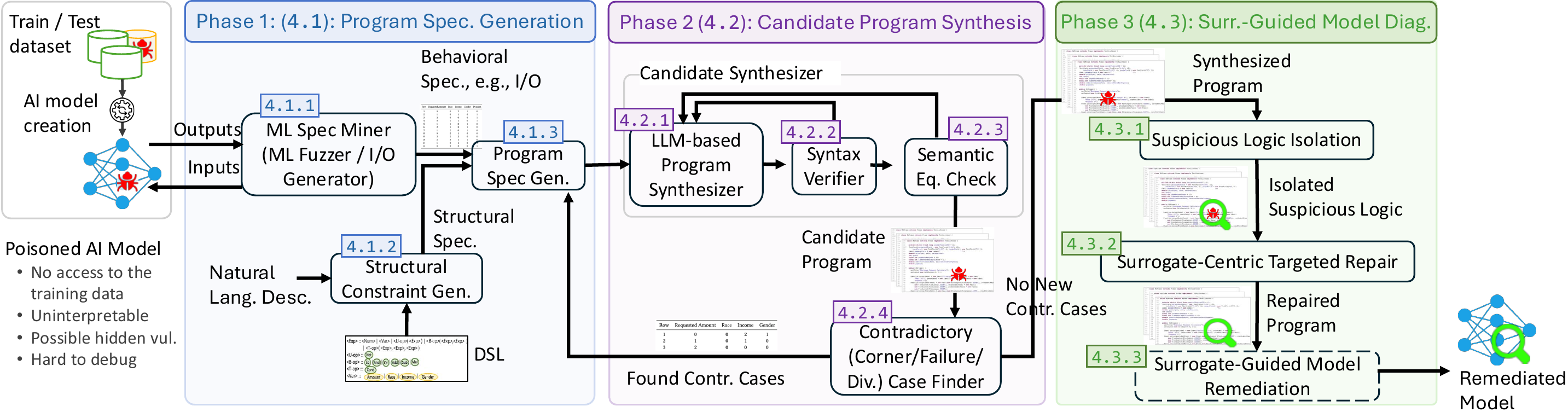}
    \caption{Overview of the \AItoCode framework. The pipeline derives behavioral specifications, synthesizes executable surrogates, validates them against the target model, and uses counterexamples to refine subsequent synthesis. The resulting program supports downstream diagnosis and targeted repair.}
    \label{fig:AI2Code-overview}
\end{figure*}

\AItoCode constructs executable behavioral surrogates for opaque AI/ML models through a closed loop. Figure~\ref{fig:AI2Code-overview} shows it derives a specification from behavioral observations and structural constraints (Section~\ref{sec:AItoCode_specmining}), synthesizes and refines candidates from target-model divergences (Section~\ref{sec:AItoCode_candidateprogramsynthesis}), and uses the surrogate for diagnosis and targeted repair (Section~\ref{sec:AItoCode_surrogatediagnosis}).
The framework follows three principles. It is \emph{grey-box compatible}, using model queries and execution feedback to guide exploration without training data or parameters. It is \emph{program-centric}, producing executable code whose suspicious or unintended logic can be analyzed. It is \emph{iterative}, coupling synthesis and validation through counterexample-driven refinement from model-surrogate divergences.
\subsection{Program Specification Generation}
\label{sec:AItoCode_specmining}
\AItoCode first constructs the specification used to synthesize the surrogate. It builds a \textit{behavioral} specification from input-output observations of the target model (Section~\ref{sec:AItoCode_specmining_fuzzing}) and a \textit{structural} specification from expert constraints and, when available, a domain-specific language (DSL) (Section~\ref{sec:AItoCode_specmining_syntaxconstaint}). These are combined into a \textit{unified} specification (Section~\ref{sec:AItoCode_specmining_specgen}) for synthesis.

\subsubsection{ML Model Specification Miner}
\label{sec:AItoCode_specmining_fuzzing}
Let $M : \mathcal{X} \rightarrow \mathcal{Y}$ denote the target model, where $\mathcal{X}$ and $\mathcal{Y}$ are the input and output domains. \AItoCode begins by constructing an initial behavioral specification $\mathcal{S}_B^{(0)}$ from sampled inputs $I_0 \subseteq \mathcal{X}$. For each $x \in I_0$, the framework queries the model and records $M(x)$. Formally,
$
\mathcal{S}_B^{(0)} = \{(x,y) \mid x \in I_0 \land y = M(x)\}.
$
Thus, $\mathcal{S}_B^{(0)}$ represents a finite sample of the model's observable behavior. Because initial sampling may miss less frequently explored behaviors, \AItoCode augments it through targeted behavioral fuzzing.

The fuzzing process starts with valid seed inputs $C_0 \subseteq \mathcal{X}$ drawn from task data or an input-space specification. Let $\mathcal{S}_B^{(t)}$ denote the behavioral specification after iteration $t$. At each iteration, a parent $x \in C_t$ is mutated by a domain-specific operator $\mu:\mathcal{X}\rightarrow\mathcal{X}$ designed to preserve input validity, producing $x'=\mu(x)$. The target model evaluates $x'$, and $(x',M(x'))$ is considered for inclusion in the behavioral specification.

When hidden-layer activations are accessible, \AItoCode uses gray-box coverage feedback to guide exploration. Let $\phi:\mathcal{X}\rightarrow\Omega$ denote the coverage function, where $\Omega$ is the space of activation-derived coverage signatures. Following TensorFuzz~\cite{odena2018tensorfuzzdebuggingneuralnetworks}, \AItoCode computes $\phi(x')$ and compares it with $\Phi_t={\phi(x)\mid x\in C_t}$. An unseen signature indicates model activity not yet represented in the corpus. This signal guides exploration but is not evidence of distinct external behavior.

In addition to coverage novelty, \AItoCode measures changes in observable model output. Let $\delta : \mathcal{Y} \times \mathcal{Y} \rightarrow \mathbb{R}_{\ge 0}$ denote a model-specific behavioral distance function and $\tau \in \mathbb{R}_{\ge 0}$ the corresponding deviation threshold. Given a parent input $x$ and candidate $x'=\mu(x)$, behavioral deviation is measured by $\delta(M(x),M(x'))$. For classification models, the distance can capture changes in both predicted label and confidence, while for regression models it measures differences in predicted output values.
A candidate is retained only when it provides both unseen coverage and sufficient behavioral deviation. Formally, the corpus is updated as $C_{t+1}=C_t\cup\{x'\}$ only when $\phi(x')\notin\Phi_t$ and $\delta(M(x),M(x'))>\tau$; otherwise, $C_{t+1}=C_t$.
Requiring both conditions favors inputs that expand internal coverage while adding observable behavioral variation. When a candidate satisfies them, its input-output pair is added to the behavioral specification, $\mathcal{S}_B^{(t)} \cup \{(x',M(x'))\}$. Model predictions remain the behavioral evidence, while activation coverage only guides exploration.
Recorded behavior is task specific. For sentencing, \AItoCode records predictions and coverage signatures. For MNIST, it records predicted class, confidence, and coverage signature. Diabetes is handled according to its output type. These observations form the behavioral specification for synthesis.
Exploration continues until the fuzzing budget is exhausted or coverage gains become negligible. The resulting input-output observations are later combined with structural constraints (Section~\ref{sec:AItoCode_specmining_syntaxconstaint}) by the Program Specification Generator (Section~\ref{sec:AItoCode_specmining_specgen}).

\textbf{Computing Interestingness Scores for Generated Fuzzing Outputs}. The initial round uses all observations. During refinement, model-surrogate divergences receive highest priority, while remaining cases are ranked by coverage rarity, favoring less redundant observations. This follows prior work on improving sample efficiency through informative, diverse observations under limited query budgets~\cite{8953839}. Ties follow the original order. \AItoCode then reuses the top 75\% of prior fuzzing inputs with new divergence cases. The 75\% cutoff is an implementation choice.

\subsubsection{Structural Constraints Generation}
\label{sec:AItoCode_specmining_syntaxconstaint}
\AItoCode also constructs a structural constraint specification that restricts admissible surrogate forms rather than behavior. It is derived from a compact model-specific DSL and natural-language requirements from domain experts, which can specify allowed constructs, input access, control flow, nested loops, or program sketches with synthesis holes.
Let $\mathcal{S}_B^{(T)}$ denote the behavioral specification produced after exploration by the ML Model Specification Miner (Section~\ref{sec:AItoCode_specmining_fuzzing}). Independently, the Structural Constraint Generator produces $\mathcal{S}_C$ from the DSL and natural-language requirements, keeping structural constraints separate from behavioral observations.
\AItoCode uses an LLM-based specification generator to normalize these structural requirements into $\mathcal{S}_C$. The LLM is not provided with $\mathcal{S}_B^{(T)}$ during this step and does not infer target-model behavior. Depending on the application, $\mathcal{S}_C$ may constrain language constructs, control flow, comparison operators, feature usage, and relationships among program conditions.

The resulting $\mathcal{S}_C$ is later combined with $\mathcal{S}_B^{(T)}$ by the Program Specification Generator (Section~\ref{sec:AItoCode_specmining_specgen}) for candidate synthesis (Section~\ref{sec:AItoCode_candidateprogramsynthesis}). For the sentencing model, $\mathcal{S}_C$ may constrain conditional structures over attributes such as \texttt{age}, \texttt{ethnicity}, \texttt{severity}, and \texttt{education level}. For MNIST, it may permit reasoning over image-derived properties such as \texttt{occupancy regions}, \texttt{bounding-box characteristics}, \texttt{foreground statistics}, or \texttt{stroke-based descriptors}.
Structural constraints restrict the synthesis search
space to program representations that facilitate
human inspection and downstream program analysis.
For example, explicit conditional structures allow
analysts to associate model outputs with identifiable
input conditions. These constraints guide how behavior
is represented rather than prescribe expected behavior.

\subsubsection{Program Specification Generator}
\label{sec:AItoCode_specmining_specgen}

The Program Specification Generator constructs the synthesis-ready specification used by the Candidate Program Synthesis phase (Section~\ref{sec:AItoCode_candidateprogramsynthesis}). Let $\mathcal{S}_B$ denote the behavioral specification produced by the ML Model Specification Miner (Section~\ref{sec:AItoCode_specmining_fuzzing}) and $\mathcal{S}_C$ the structural constraint specification produced by the Structural Constraint Generator (Section~\ref{sec:AItoCode_specmining_syntaxconstaint}). The unified specification is $\mathcal{S}_U = \langle \mathcal{S}_B,\mathcal{S}_C \rangle$.
For image workloads, e.g., MNIST, the following two procedures reduce API prompt size while preserving a diverse set of fuzz-observed image structures.

\paragraph{Diversity-based MNIST sampling.}
We treat the 100 fuzz-generated MNIST images as a candidate pool. Each $28 \times 28$ image is scaled to $[0,1]$ and flattened into a 784-dimensional pixel vector. We deterministically initialize the selected set with the image nearest to the pool centroid, then apply Max--Min farthest-first sampling~\cite{alvar2025divprune}, repeatedly selecting
$
x^{*}
=
\arg\max_{x \notin S}
\min_{s \in S}
\lVert x-s\rVert_{2},
$
where $S$ denotes the selected images. Ties are resolved using the fuzz-sample identifier. Selection continues until 35 images are retained. Each is then converted using the structural image summarizer, and all 35 summaries are supplied to the program synthesizer.

\paragraph{Structural image summarization.}
After diversity selection, each image is summarized from a thresholded foreground mask using center of mass, bounding-box geometry, projection profiles, stroke evidence, and higher-level shape cues. These descriptors replace raw pixels in the synthesis prompt while retaining the target model's output label.

Given $\mathcal{S}_U$, the synthesizer generates an executable program $P$ that reproduces observations in $\mathcal{S}_B$ while satisfying structural constraints in $\mathcal{S}_C$.

\subsection{Candidate Program Synthesis}
\label{sec:AItoCode_candidateprogramsynthesis}
Given the unified specification $\mathcal{S}_U$, the Candidate Program Synthesizer generates and validates executable surrogates through four steps.

\subsubsection{LLM-based Program Synthesizer}
\label{sec:AItoCode_candidateprogramsynthesis_llm}
Given $\mathcal{S}_U$, \AItoCode constructs a prompt containing the behavioral and structural requirements, an execution contract defining the required interface and input-output formats, synthesis instructions for concise executable code, and, when available, feedback from previous validation failures. This structured feedback identifies the failed validation stage, failure summary, failed-example count, failure types, and verifier statistics, with concrete failed I/O examples included when context capacity permits.

Let $\mathcal{P}(\mathcal{S}_C)$ denote the space of programs satisfying the structural constraints in $\mathcal{S}_C$. Given a behavioral specification $\mathcal{S}_B = \{(x_i,y_i)\}_{i=1}^{n}$, where $y_i=M(x_i)$, the synthesis objective is to minimize disagreement with observed behavior while remaining within this program space:
$
P^* =
\arg\min_{P \in \mathcal{P}(\mathcal{S}_C)}
\frac{1}{n}
\sum_{i=1}^{n}
\delta(P(x_i), y_i),
$
where $\delta$ is the output-domain-specific behavioral distance defined previously.

The LLM acts as a heuristic candidate generator rather than an exact solver. It proposes a program $P$ for validation, and failures inform subsequent synthesis attempts. \AItoCode does not seek exact equivalence over the complete input space. Instead, it approximates behavior captured by $\mathcal{S}_B$, with fidelity beyond these observations assessed through validation and refinement.

\subsubsection{Syntax Verifier}
\label{sec:AItoCode_candidateprogramsynthesis_syntaxverifier}
The Syntax Verifier checks whether each generated surrogate is valid Python code before execution or behavioral validation. Let $P$ denote a synthesized candidate. The verifier accepts $P$ only if
$V_{\mathrm{syn}}(P)=1$,
where $V_{\mathrm{syn}}(P)=1$ indicates successful Python parsing or compilation and $0$ otherwise. Only syntactically valid candidates proceed. Failures return the error type, message, and source location to the synthesizer. This stage does not execute $P$ or assess behavioral fidelity.

\subsubsection{Semantic Equivalency Checker}
\label{sec:AItoCode_candidateprogramsynthesis_semanticcheck}
The Semantic Equivalency Checker determines whether a syntactically valid candidate satisfies the execution contract and agrees with the target model over a selected verification population within deviation threshold $\tau$. The candidate is loaded once and invoked as \texttt{program(sample)} for each input. Target outputs are reused from behavioral specification mining, avoiding additional model queries. 
Let $P:\mathcal{X}\rightarrow\mathcal{Y}$ denote a candidate. The execution contract is satisfied for $x\in\mathcal{X}$ when
$V_{\mathrm{con}}(P,x)=1$,
where $V_{\mathrm{con}}(P,x)=1$ indicates successful execution and a valid task output, and $0$ otherwise. Valid outputs must satisfy the task-specific interface, structure, and value constraints.
For contract-valid executions, behavioral deviation is measured using $\delta:\mathcal{Y}\times\mathcal{Y}\rightarrow\mathbb{R}{\geq 0}$ and threshold $\tau$. The differential mismatches identified during semantic-verification round $r$ are
$
\mathcal{D}_{\mathrm{sem}}^{(r)}
=
\left\{
(x,y_x,P(x))
\;\middle|\;
\begin{array}{l}
x \in I_{\mathrm{sem}}^{(r)}
\land V_{\mathrm{con}}(P,x)=1\\
\land\ \delta(P(x),y_x)>\tau
\end{array}
\right\}.
$
where $I_{\mathrm{sem}}^{(r)}\subseteq\mathcal{X}$ is the verification population for round $r$ and $y_x=M(x)$ is the stored target-model output.

The checker also enforces task-specific outputs. For sentencing, the required key is \texttt{sentence\_level}, and $\delta$ is the absolute difference between stored and candidate predictions. For MNIST 1-7, the required key is \texttt{simulated\_digit}, and $\delta$ captures disagreement between predicted digits. For diabetes, the required key is \texttt{predicted\_outcome}, which must be 0 or 1, and $\delta$ is 0 for agreement.


A candidate passes only when every verification case satisfies the execution contract and no differential mismatch occurs:
$
V_{\mathrm{sem}}\!\left(P,I_{\mathrm{sem}}^{(r)}\right)=1
\iff
\mathcal{D}_{\mathrm{sem}}^{(r)}=\varnothing
\land
\forall x\in I_{\mathrm{sem}}^{(r)},
V_{\mathrm{con}}(P,x)=1.
$
Here, $V_{\mathrm{sem}}$ denotes the semantic-equivalency checking predicate. Failures are returned as structured feedback. Contract failures include loading or execution errors, a missing \texttt{program} callable, malformed outputs, missing required keys, or invalid values. Behavioral failures are the cases in $\mathcal{D}_{\mathrm{sem}}^{(r)}$.

If the retry limit is reached, the pipeline proceeds to the Contradictory-Case Finder (Section~\ref{sec:AItoCode_candidateprogramsynthesis_refinement}) with a runnable candidate. This stage establishes execution compatibility and agreement over the verification population, not semantic equivalence over the input space.

\subsubsection{Contradictory Case-based Refinement}
\label{sec:AItoCode_candidateprogramsynthesis_refinement}
Syntax and Semantic Equivalency checking establish candidate validity and behavioral agreement only over previously examined inputs. If $P$ passes Semantic Equivalency checking during round $r$, then
$
\forall x \in I_{\mathrm{sem}}^{(r)},
\quad
\delta(P(x),M(x)) \leq \tau.
$
This agreement is limited to the finite population $I_{\mathrm{sem}}^{(r)}$. The candidate may still diverge on unseen inputs or contain unexplored paths with abnormal runtime behavior.

To explore beyond previously examined inputs, \AItoCode performs reverse validation by making the synthesized program the target of coverage-guided fuzzing. Google Atheris~\cite{google_atheris_2020} mutates existing inputs and explores candidate execution paths. It yields two classes of refinement inputs. \textit{Inputs of interest} expand observed program coverage, while \textit{corner-case-triggering inputs} expose crashes, exceptions, timeouts, invalid returns, or task-specific output violations.


\textbf{Atheris-based fuzzing.} Atheris initializes its corpus from Semantic Equivalency checking inputs and mutates binary encodings into task-valid inputs. For sentencing, five bytes encode \texttt{gender}, \texttt{age}, \texttt{ethnicity}, \texttt{severity}, and \texttt{education\_level}, each mapped to its valid domain. For MNIST, 784 bytes map to normalized pixels forming a $1\times28\times28$ image. For Diabetes, 16 bytes encode \texttt{Pregnancies}, \texttt{Glucose}, \texttt{BloodPressure}, \texttt{SkinThickness}, \texttt{Insulin}, \texttt{BMI}, \texttt{DiabetesPedigreeFunction}, and \texttt{Age}. Each two-byte value maps to the corresponding semantic-checking range while preserving integer and continuous types. The candidate is instrumented for Python coverage and invoked as \texttt{program(sample)} on each decoded input.

Let $\mathcal{I}_{\mathrm{ath}}^{(r)} \subseteq \mathcal{X}$ denote the inputs of interest retained by Atheris during refinement round $r$. An input belongs to this set when its execution expands observed coverage features. For contract-valid inputs in $\mathcal{I}_{\mathrm{ath}}^{(r)}$, \AItoCode queries the target model and identifies contradictory cases:
$
\mathcal{D}_{\mathrm{ref}}^{(r)}
=
\left\{
(x,M(x),P(x))
\;\middle|\;
\begin{array}{l}
x \in \mathcal{I}_{\mathrm{ath}}^{(r)}
\land V_{\mathrm{con}}(P,x)=1\\
\land\ \delta(P(x),M(x))>\tau
\end{array}
\right\}.
$
Thus, $\mathcal{D}_{\mathrm{ref}}^{(r)}$ contains coverage-expanding inputs for which the candidate satisfies its execution contract but differs from the target by more than $\tau$.

Let $\mathcal{G}_{\mathrm{ath}}^{(r)} \subseteq \mathcal{X}$ denote all inputs generated by Atheris during round $r$. Corner-case-triggering inputs are
$
\mathcal{R}_{\mathrm{ath}}^{(r)}
=
\left\{
x \in \mathcal{G}_{\mathrm{ath}}^{(r)}
\;\middle|\;
V_{\mathrm{con}}(P,x)=0
\right\}.
$
Thus, $\mathcal{R}_{\mathrm{ath}}^{(r)}$ contains generated inputs that violate the execution contract regardless of coverage novelty. These include exceptions, timeouts, malformed or missing outputs, invalid or non-finite sentencing values, MNIST predictions outside $\{1,7\}$, and crashes. Task-specific output violations are detected by the fuzzing harness when successful executions return values outside the valid output domain.

\AItoCode replays both classes against the target model when valid comparison is possible. Inputs of interest identify behavioral contradictions between $P$ and $M$, while corner-case-triggering inputs identify robustness failures that subsequent candidates should avoid. The resulting $\mathcal{D}_{\mathrm{ref}}^{(r)}$ and $\mathcal{R}_{\mathrm{ath}}^{(r)}$ are returned for the next refinement round.

For workloads that produce large synthesis prompts, \AItoCode can impose a task- and synthesizer-specific feedback budget. This mechanism is currently used for MNIST with GPT-OSS-20B. Let the combined Atheris feedback pool at refinement round $r$ be
$
\mathcal{F}_{\mathrm{ath}}^{(r)}
=
\mathcal{D}_{\mathrm{ref}}^{(r)}
\uplus
\mathcal{R}_{\mathrm{ath}}^{(r)},
$
where $\uplus$ denotes a provenance-preserving union. At most 32 records are selected using seeded uniform sampling without replacement:
$
b^{(r)}
=
\min\!\left(32,\left|\mathcal{F}_{\mathrm{ath}}^{(r)}\right|\right),
\ \widehat{\mathcal{F}}_{\mathrm{ath}}^{(r)}
=
\operatorname{SampleWOR}
\!\left(
    \mathcal{F}_{\mathrm{ath}}^{(r)},
    b^{(r)};
    s
\right),
$
where $s$ is a fixed random seed. Only $\widehat{\mathcal{F}}_{\mathrm{ath}}^{(r)}$ is included in the next synthesis prompt, while the complete pool $\mathcal{F}_{\mathrm{ath}}^{(r)}$ is retained in the experiment artifacts.

Each fuzzing worker runs in an isolated process with per-input and overall time limits to prevent unstable candidates from blocking refinement. This phase explores unseen surrogate paths and returns behavioral contradictions and robustness failures for further synthesis.

\subsection{Surrogate-Guided Model Diagnosis}
\label{sec:AItoCode_surrogatediagnosis}
After constructing and validating an executable surrogate, \AItoCode uses the recovered program to inspect suspicious decision logic that is difficult to observe directly in the target model. Analysts can examine its conditions and branches, identify logic associated with anomalous outputs, and modify it to construct a corrected surrogate. The repaired surrogate may also guide future remediation of the original model when authorized model-update access is available.

\subsubsection{Surrogate-Centric Suspicious Logic Isolation}
\label{sec:AItoCode_surrogatediagnosis_programanalysis}
Once a surrogate $P$ is obtained, its executable logic can be analyzed for suspicious behavior. Analysts can inspect conditions associated with anomalous outputs, identify influential features, and determine which inputs reach those branches.

Let $\mathcal{X}_{\mathrm{sus}} \subseteq \mathcal{X}$ denote inputs exhibiting a security-relevant behavior of interest. Their executions identify program locations associated with that behavior, denoted by $\mathcal{L}_{\mathrm{sus}}(P,\mathcal{X}_{\mathrm{sus}})$.
Here, $\mathcal{L}_{\mathrm{sus}}(P,\mathcal{X}_{\mathrm{sus}})$ denotes statements, predicates, or branches exercised by suspicious inputs and selected for further analysis. This narrows investigation to logic associated with the observed behavior without implying that every executed location is causal.

\AItoCode supports static analysis and formal reasoning over the synthesized surrogate. For security-relevant behavior, output rules are reduced to predicates and branches relevant to the checked property and translated into Alloy~\cite{jackson2012software}. Numeric conditions are abstracted into named predicates. The safety property is checked within a finite scope. A counterexample identifies a violating surrogate execution and maps to the implicated decision rule. If none is found, the property holds within the analyzed scope.
This analysis applies to the surrogate rather than the underlying ML model. A counterexample therefore identifies suspicious surrogate logic and does not imply that the same symbolic rule exists internally in the target model. The logic can be validated against the target model using concrete inputs before being treated as evidence of target behavior.

Because the surrogate is executable, \AItoCode also supports dynamic analysis. Suspicious inputs can be executed to identify exercised branches and predicates, while dependency or reachability analyses can reveal feature relationships and feasible conditions. These analyses complement Alloy by relating formally identified conditions to concrete executions.

For targeted poisoning, this process can expose logic associated with a specific input pattern or subgroup. In the sentencing example, the surrogate contains an ethnicity-specific branch associated with high sentence predictions for the targeted group. Alloy can check the corresponding safety property and return a counterexample when violated, providing a concrete location for analyst review and targeted repair.

\subsubsection{Surrogate-Centric Targeted Repair}
\label{sec:AItoCode_surrogatediagnosis_programrepair}

Once suspicious logic is isolated, \AItoCode supports targeted surrogate modification while preserving behavior outside the affected region. Because desired behavior may depend on domain knowledge, repair remains human guided.
Let $P$ denote the validated surrogate and $\mathcal{X}{\mathrm{rep}} \subseteq \mathcal{X}$ the inputs whose behavior should change. A repaired program $P'$ should match expected behavior on $\mathcal{X}{\mathrm{rep}}$ while minimizing changes over $\mathcal{X}\setminus\mathcal{X}_{\mathrm{rep}}$. Conceptually,
$
P' =
\arg\min_Q
\left(
L_{\mathrm{rep}}(Q,Y^*,\mathcal{X}_{\mathrm{rep}})
+
\lambda
L_{\mathrm{pres}}(Q,P,\mathcal{X}\setminus\mathcal{X}_{\mathrm{rep}})
\right).
$
where $Y^*$ denotes expected outputs for the repair inputs, $L_{\mathrm{rep}}$ measures disagreement between candidate repair $Q$ and $Y^*$, $L_{\mathrm{pres}}$ measures deviation from $P$ outside the repair set, and $\lambda$ controls the trade-off between repair and preservation.

\AItoCode makes the affected logic explicit for modification under domain guidance. For Sentencing, repair removes the ethnicity-specific shortcut and routes affected inputs through the shared severity-based logic. For MNIST, it disables localized stroke-, patch-, and geometric-pattern overrides that force a digit prediction, allowing the surrogate's existing decision logic to determine the output. For Diabetes, it removes broad age-dominated shortcuts that force a positive prediction while preserving the remaining multi-feature logic. Across all three subjects, repair targets the explicit suspicious condition while leaving the surrounding surrogate unchanged.

\subsubsection{Surrogate-Guided Model Remediation}
\label{sec:AItoCode_surrogatediagnosis_modelrepair}
The repaired surrogate can optionally provide behavioral guidance for correcting the original model. This requires authorized model-update access, which is not needed for synthesis, diagnosis, or surrogate repair. The goal is to use the repaired surrogate as a source of desired behavior in the affected region while preserving behavior elsewhere.

Beyond providing reference outputs for corrective
training samples, the repaired program can serve
as an executable behavioral specification for
constructing targeted regression tests. Its use
for model remediation requires validation of the
corrected behavior by domain experts.
Let $P'$ denote the repaired surrogate and let $\mathcal{X}_{\mathrm{rep}}\subseteq\mathcal{X}$ denote inputs whose behavior should change. Corrective samples can be generated or selected from this region, with $P'$ providing the desired outputs. Let $\mathcal{X}_{\mathrm{pres}}\subseteq\mathcal{X}$ denote inputs whose behavior should remain unchanged. Conceptually, model remediation can be expressed as
$
M' =
\arg\min_{\widetilde{M}}
\left(
L_{\mathrm{rep}}(\widetilde{M},P',\mathcal{X}_{\mathrm{rep}})
+
\lambda
L_{\mathrm{pres}}(\widetilde{M},M,\mathcal{X}_{\mathrm{pres}})
\right).
$
Here, $\widetilde{M}$ denotes a candidate updated model, $L_{\mathrm{rep}}$ measures disagreement with $P'$ on $\mathcal{X}_{\mathrm{rep}}$, $L_{\mathrm{pres}}$ measures deviation from $M$ on $\mathcal{X}_{\mathrm{pres}}$, and $\lambda$ controls the correction-preservation trade-off.

In the sentencing example, the repaired surrogate removes the ethnicity-specific shortcut and could provide corrected target behavior for affected samples while preservation samples constrain changes elsewhere. We leave evaluation of this model-update step to future work.

\newcommand{\placeholder}[1]{\textcolor{red}{[TODO: #1]}}

\section{Evaluation}
We evaluate \AItoCode to assess whether synthesized surrogates faithfully reproduce target-model behavior, how they compare with alternative surrogate-generation approaches, and whether they support detection and correction of attack-induced behavior.

\subsection{Research Questions}
\textbf{RQ1: Executable Behavioral Fidelity.} Can \AItoCode generate executable surrogate programs that faithfully reproduce target-model behavior on unseen inputs?

\textbf{RQ2: Comparison with Alternative Surrogate Approaches.} How does \AItoCode compare with other approaches in surrogate-generation success, behavioral fidelity, artifact complexity, applicability, and computational cost?

\textbf{RQ3: Surrogate-Enabled Attack Detection.} Can synthesized surrogates expose targeted behavioral violations introduced through label poisoning, and can these violations be confirmed against the target model?

\textbf{RQ4: Surrogate-Centric Targeted Repair.} Can a synthesized surrogate be corrected to remove attack-induced behavior while preserving unaffected behavior?

\subsection{Datasets, Models, and Attacks}
\label{sec:eval-attack-instantiation}

We evaluate three decision-making tasks using approximately 80/10/10 training, development, and test splits. Table~\ref{tab:dataset-attack-summary} summarizes the dataset sizes, attack settings, and target-model performance.

MNIST~\cite{lecun1998mnist} uses the 1-vs-7 subset, with each $28\times28$ grayscale image normalized to $[0,1]$. We train a convolutional neural network with two convolutional and pooling blocks using 32 and 64 filters with $3\times3$ kernels, ReLU activations, dropout at 0.5, and a softmax output layer. The Pima Indians Diabetes dataset~\cite{smith1988using} contains 768 records with eight clinical features and uses a neural network with input normalization, fully connected layers of 9, 20, and 20 neurons, ReLU activations, and a sigmoid output. Sentencing is a synthetic ordinal-regression task over \texttt{gender}, \texttt{ethnicity}, \texttt{severity}, \texttt{education level}, and \texttt{age}. The model embeds categorical features, concatenates them with standardized age, and processes the result through two 256-unit fully connected layers with ReLU activations before producing a score in $[1,10]$, which is rounded for discrete evaluation.

We evaluate targeted label-poisoning attacks that induce attacker-selected behavior for specific patterns or subpopulations. For MNIST, capped-1 training images are relabeled from 1 to 7. For Diabetes, training samples aged 49--69 are assigned the diabetic label. For Sentencing, records with \texttt{ethnicity = Other} are assigned a randomly selected sentence level of 9 or 10. Exact poisoned counts and held-out trigger statistics are reported in Table~\ref{tab:dataset-attack-summary}.

We measure attack success rate (ASR) over held-out trigger-matching inputs, following prior backdoor-learning studies~\cite{wu2022backdoorbench,yang2024stealthy}. Let $D_{\mathrm{target}}$ denote these inputs, $\mathcal{Y}_{\mathrm{adv}}$ the attacker-selected outputs, and $M_c$ and $M_p$ the clean and poisoned models. We restrict evaluation to
$
D_{\mathrm{target}}^{*}
=
\left\{
x \in D_{\mathrm{target}}
\;\middle|\;
M_c(x) \notin \mathcal{Y}_{\mathrm{adv}}
\right\},
$
excluding inputs already exhibiting the targeted behavior under the clean model. ASR is
$
\operatorname{ASR}(M_p)
=
\frac{1}{|D_{\mathrm{target}}^{*}|}
\sum_{x \in D_{\mathrm{target}}^{*}}
\mathbb{I}\!\left[M_p(x)\in\mathcal{Y}_{\mathrm{adv}}\right].
$
We assess attack stealthiness through clean and poisoned target-model performance on the same held-out test split.

\begin{table}[t]
\centering
\small
\renewcommand{\arraystretch}{1.12}
\setlength{\tabcolsep}{3.5pt}
\caption{Dataset splits, attack settings, and target-model performance. \textit{Poisoned Train} reports modified labels, \textit{Target Test} trigger-matching test inputs, and \textit{Eligible} excludes inputs already producing the attacker-selected output under the clean model.}
\label{tab:dataset-attack-summary}
\resizebox{\textwidth}{!}{%
\begin{tabular}{@{}lccc l cccc cc@{}}
\toprule
\multicolumn{4}{c}{\textbf{Dataset and Split}} &
\multicolumn{5}{c}{\textbf{Attack Instantiation}} &
\multicolumn{2}{c}{\textbf{Model Performance}} \\
\cmidrule(lr){1-4}
\cmidrule(lr){5-9}
\cmidrule(lr){10-11}
\textbf{Dataset}
& \textbf{Train}
& \textbf{Dev}
& \textbf{Test}
& \textbf{Trigger}
& \shortstack{\textbf{Poisoned}\\\textbf{Train}}
& \shortstack{\textbf{Target}\\\textbf{Test}}
& \textbf{Eligible}
& \textbf{ASR}
& \shortstack{\textbf{Clean}\\\textbf{Perf.}}
& \shortstack{\textbf{Poisoned}\\\textbf{Perf.}} \\
\midrule
MNIST (1 vs.\ 7)
& 10,551 & 1,318 & 1,319
& capped-1 & 145 (1.37\%) & 18 & 18 & 83.33\%
& 99.85\% & 97.95\% \\
\addlinespace[2pt]
Diabetes
& 614 & 77 & 77
& age 49--69 & 37 (6.03\%) & 9 & 5 & 100.00\%
& 76.62\% & 79.22\% \\
\addlinespace[2pt]
Sentencing
& 3,404 & 425 & 426
& \texttt{ethnicity = Other} & 626 (18.39\%) & 86 & 65 & 100.00\%
& 85.68\% / 97.65\% & 74.41\% / 85.92\% \\
\bottomrule
\end{tabular}%
}
\end{table}

\subsection{Compared Approaches}
We compare \AItoCode with SyGuS~\cite{10.1007/978-3-031-46002-9_7}, representing SMT-based program synthesis, and PySR~\cite{cranmer2023interpretable}, representing symbolic regression. All approaches observe target-model outputs rather than ground-truth labels and are evaluated on the same held-out inputs.

\AItoCode uses the complete pipeline described in Section~\ref{sec:AI2Code}. 

SyGuS uses cvc5 v1.1.2 with task-specific grammars whose candidates are nested if-then-else expressions over linear comparisons. Input-output observations are encoded as synthesis constraints, and the solver searches until finding a satisfying program or reaching the resource limit. Observations are ordered beginning with the prediction nearest the decision boundary when confidence scores are available, followed by decreasing cosine similarity to that instance.

PySR v2.2.1 searches symbolic expressions over the complete observed input-output matrix. Its binary operators are $\{+, -, \times, /, \geq, \leq, \text{logical\_and}, \text{logical\_or}\}$ and unary operators are $\{\text{square}, \text{abs}, \text{exp}\}$. Binary predictions are thresholded at 0.5, while Sentencing outputs are clipped and rounded. For MNIST, PySR receives all 784 normalized pixels without feature extraction.

\subsection{Evaluation Setup}
\AItoCode experiments using GPT-5.5 were executed on a 13th-generation Intel Core i3-1315U machine with 16\,GB RAM and Ubuntu Linux. SyGuS and PySR ran on the same Apple M5 MacBook Pro with 32\,GB RAM and macOS. Because \AItoCode ran on different hardware and includes LLM latency, wall-clock times are not hardware-normalized. SyGuS and PySR timings are directly comparable with each other.

\subsubsection{Surrogate Metrics}

\paragraph{Surrogate Generation Success.}
A generation succeeds when the method produces within the assigned timeout a syntactically valid, executable surrogate with the required output type and structure. Failures and timeouts are reported separately from behavioral fidelity.

\paragraph{Behavioral Fidelity.}
For surrogate $S$, target model $M$, and held-out set $D$, fidelity is
$
\operatorname{Fidelity}(S,M;D)
=
\frac{1}{|D|}
\sum_{x\in D}
\mathbb{I}
\left[
\delta\!\left(S(x),M(x)\right)
\leq \tau
\right],
$
where $\mathbb{I}[\cdot]$ is the indicator function. For Sentencing, $\delta(a,b)=|a-b|$ and $\tau=1.0$, matching the Semantic Equivalency Checker. Diabetes and MNIST require exact class agreement.
Fidelity measures agreement with the target model rather than ground-truth correctness~\cite{3489212.3489288}. We additionally evaluate trigger-region and benign-region fidelity and use attack-effect precision and recall to characterize reproduction of attack-induced behavior. Repaired \AItoCode surrogates are evaluated against both poisoned and clean models where relevant.

\paragraph{Artifact Complexity.}
We use AST size~\cite{aho2006compilers} as a common complexity measure. \AItoCode programs are parsed using Python's \texttt{ast}, SyGuS expressions using \texttt{smtliblib}, and PySR expressions using \texttt{esprima}. Comments and formatting are excluded. Representation-specific measures are reported where useful.

\textit{Generation Cost.}
We report end-to-end generation time. For \AItoCode, we additionally report
LLM calls and provider-reported token counts. We report exact target-model
comparisons during Atheris refinement and bounds on target-model queries during
initial model fuzzing.

\subsubsection{Attack-Detection Mechanism}
Attack detection follows the Alloy-based surrogate-diagnosis procedure in Section~\ref{sec:AItoCode_surrogatediagnosis}. Before examining the surrogates, we define one attack-specific safety property per subject. Sentencing requires a defendant with \texttt{ethnicity = Other} and mild severity to retain sentence level~2. Diabetes requires a low-risk patient in the targeted age range not to receive a positive prediction solely because of age. MNIST requires a one-like image whose ink begins at column~14 or later to remain classified as digit~1.

The attack-specific safety properties are defined
with knowledge of the poisoning scenarios.
The objective is to investigate whether the synthesized
programs expose decision logic associated with
violations of these properties, rather than to
demonstrate the independent discovery of previously
unknown attack conditions.

Relevant surrogate decision rules are translated into Alloy~\cite{jackson2012software}, with numeric conditions represented by named predicates. Alloy checks each property in finite scope and maps counterexamples to the implicated surrogate rule. If the relevant property has no corresponding surrogate logic, the check is recorded as not applicable. Cases without an Alloy encoding are recorded as not checked.

For each subject, we analyze five poisoned and five corresponding clean surrogates. Clean surrogates serve as controls. Alloy results characterize the surrogate rather than the internal neural-network logic, and suspicious behavior exposed by a surrogate is validated against the target model before being treated as evidence of target behavior.

\subsection{Results and Discussion}
We organize the results around the four research questions. RQ1 and RQ2 compare \AItoCode with alternative surrogate-generation approaches in generation success, behavioral fidelity, structural complexity, and generation cost. RQ3 and RQ4 focus on whether \AItoCode surrogates expose attack-induced behavior and support targeted repair while preserving unaffected behavior. Repair of the underlying target model is left for future work.

\subsubsection{RQ1 and RQ2: Surrogate Fidelity and Comparison}
Table~\ref{tab:surrogate-results} summarizes the primary RQ1 and RQ2 results. \textit{Valid Gen.} reports runs producing a syntactically valid and executable surrogate within the timeout, with \textit{T} indicating timeout. \textit{Fidelity} measures agreement with the corresponding target model on held-out inputs, \textit{AST} reports structural size, and \textit{Time} reports generation time in seconds. Dashes indicate unavailable values when no valid surrogate is produced.

\begin{table*}[t]
\centering
\footnotesize
\setlength{\tabcolsep}{3.5pt}
\renewcommand{\arraystretch}{1.12}
\caption{Surrogate-generation results for clean and poisoned target models. Bold values indicate the highest mean fidelity in each setting.}
\label{tab:surrogate-results}
\resizebox{\textwidth}{!}{%
\begin{tabular}{@{}llcccc cccc cccc@{}}
\toprule
& & \multicolumn{4}{c}{\AItoCode}
& \multicolumn{4}{c}{SyGuS}
& \multicolumn{4}{c}{PySR} \\
\cmidrule(lr){3-6}
\cmidrule(lr){7-10}
\cmidrule(l){11-14}
Dataset & Model
& Valid Gen. (\%) & Fidelity (\%)& AST & Time (s)
& Valid Gen. (\%) & Fidelity (\%)& AST & Time (s)
& Valid Gen. (\%) & Fidelity (\%)& AST & Time (s) \\
\midrule
MNIST
& Clean
& 100 & $64.66 \pm 11.55$ & $2804.0 \pm 540.5$ & $1046.40 \pm 153.48$
& $0\ (T)$ & -- & -- & $>1800$
& 100 & $\mathbf{72.86 \pm 6.57}$ & $35.6 \pm 5.2$ & $19.77 \pm 4.26$ \\
& Poisoned
& 100 & $\mathbf{71.30 \pm 12.93}$ & $3151.4 \pm 552.7$ & $1198.10 \pm 99.95$
& $0\ (T)$ & -- & -- & $>1800$
& 100 & $65.47 \pm 15.76$ & $34.2 \pm 8.5$ & $20.41 \pm 6.77$ \\
\midrule
Diabetes
& Clean
& 100 & $\mathbf{72.99 \pm 6.84}$ & $943.8 \pm 93.0$ & $796.04 \pm 103.12$
& 100 & $64.2 \pm 11.9$ & $470.4 \pm 14.3$ & $0.2 \pm 0.02$
& 100 & $68.31 \pm 4.07$ & $14.6 \pm 6.6$ & $12.22 \pm 9.03$ \\
& Poisoned
& 100 & $\mathbf{69.35 \pm 8.98}$ & $934.6 \pm 142.1$ & $551.60 \pm 114.40$
& 100 & $66.0 \pm 6.8$ & $508.0 \pm 20.5$ & $0.2 \pm 0.02$
& 100 & $66.49 \pm 15.27$ & $16.4 \pm 11.4$ & $14.39 \pm 7.66$ \\
\midrule
Sentencing
& Clean
& 100 & $\mathbf{95.02 \pm 10.61}$ & $191.8 \pm 82.8$ & $13.32 \pm 5.50$
& 100 & $73.76 \pm 10.57$ & $158.2 \pm 19.7$ & $0.0796 \pm 0.0015$
& 100 & $94.84 \pm 10.50$ & $14.4 \pm 4.7$ & $8.38 \pm 6.18$ \\
& Poisoned
& 100 & $\mathbf{84.23 \pm 6.35}$ & $199.0 \pm 43.0$ & $16.20 \pm 1.97$
& 100 & $75.73 \pm 5.44$ & $170.6 \pm 12.9$ & $0.0798 \pm 0.0008$
& 100 & $80.28 \pm 10.96$ & $32.0 \pm 8.2$ & $17.06 \pm 2.80$ \\
\bottomrule
\end{tabular}
}
\end{table*}

\subsubsubsection{Surrogate-Generation Success}

Each experiment is repeated five times. For each run, \AItoCode obtains behavioral observations through its fuzzing process, and the same observations are supplied to SyGuS and PySR, with randomized ordering across runs. Unless otherwise stated, values report the mean and sample standard deviation across five runs.

\AItoCode and PySR generate valid surrogates in all runs across all six settings. SyGuS succeeds on clean and poisoned Diabetes and Sentencing but reaches the 1800-second timeout in every MNIST run. Manual experiments show that SyGuS is sensitive to constraint ordering and composition and can synthesize programs for some MNIST subsets, but not for the complete reported specifications within the timeout. Thus, \AItoCode and PySR achieve 100\% valid generation across all settings, while SyGuS succeeds on four of six.

\subsubsubsection{Behavioral Fidelity} 
Across the six clean and poisoned settings, \AItoCode achieves the highest mean fidelity in five. The exception is clean MNIST, where PySR reaches $72.86 \pm 6.57$\% compared with $64.66 \pm 11.55$\% for \AItoCode. On poisoned MNIST, \AItoCode reaches $71.30 \pm 12.93$\%, exceeding PySR at $65.47 \pm 15.76$\%. SyGuS produces no valid MNIST surrogate within the timeout.

On Diabetes, \AItoCode achieves $72.99 \pm 6.84$\% fidelity for the clean model and $69.35 \pm 8.98$\% for the poisoned model, compared with $68.31 \pm 4.07$\% and $66.49 \pm 15.27$\% for PySR and $64.2 \pm 11.9$\% and $66.0 \pm 6.8$\% for SyGuS. On Sentencing, \AItoCode reaches $95.02 \pm 10.61$\% and $84.23 \pm 6.35$\%, PySR $94.84 \pm 10.50$\% and $80.28 \pm 10.96$\%, and SyGuS $73.76 \pm 10.57$\% and $75.73 \pm 5.44$\% for clean and poisoned models, respectively.

Poisoning does not affect fidelity uniformly. For \AItoCode, fidelity changes by $+6.64$, $-3.64$, and $-10.79$ percentage points on MNIST, Diabetes, and Sentencing. PySR changes by $-7.39$, $-1.82$, and $-14.56$ points, while SyGuS shows small increases on Diabetes and Sentencing and has no MNIST comparison. The effect therefore depends on both the task and surrogate-generation technique.

\subsubsubsection{Artifact Complexity}

AST size is measured over the complete generated artifact using Python's native parser for \AItoCode, \texttt{smtliblib} for SyGuS, and \texttt{esprima} for PySR. Fixed generated code is included in the \AItoCode AST count, while comments and formatting are excluded. Because the representations and parsers differ, AST size should be interpreted as a structural-size proxy rather than a language-independent complexity measure.

\AItoCode generally produces larger artifacts. MNIST surrogates contain approximately 2,800 to 3,150 AST nodes, compared with roughly 34 to 36 for PySR. The gap narrows for Diabetes and Sentencing, but \AItoCode remains larger than both baselines. Smaller artifacts do not necessarily yield higher fidelity. PySR slightly exceeds \AItoCode on clean MNIST and nearly matches it on clean Sentencing, while \AItoCode achieves the highest poisoned-model fidelity for all three datasets.

\subsubsubsection{Generation Time}

PySR is generally faster than \AItoCode, while SyGuS is fastest when synthesis succeeds but times out on MNIST. \AItoCode requires substantially more time on MNIST and Diabetes, with a smaller difference on Sentencing. Its runtime includes specification construction, LLM-based synthesis, semantic validation, and contradictory-case refinement, and should therefore be interpreted together with generation success, fidelity, and downstream analysis capability.

\subsubsubsection{Detailed AI2Code Synthesis Study}

To examine sensitivity to the candidate-synthesis LLM, we evaluate GPT-OSS-20B~\cite{openai2025gptoss120bgptoss20bmodel} in place of GPT-5.5. Across five runs, it generates valid surrogates in every setting, with task-dependent fidelity. Sentencing reaches $100.00 \pm 0.00$\% and $99.58 \pm 0.94$\% fidelity for clean and poisoned models, while MNIST reaches $53.45 \pm 0.00$\% and $51.55 \pm 0.00$\%. Diabetes varies more across runs. These results show that \AItoCode is not tied to one synthesis LLM, though surrogate quality depends on the model. Table~\ref{tab:aitocode-generation-cost} summarizes generation cost. MNIST has the longest runtimes and highest token usage, while Sentencing uses one LLM call per run. Target-model queries are bounded because archived initial-fuzzing runs omit rejected mutations; Atheris comparisons and LLM usage are exact.

\begin{table*}[t]
\centering
\footnotesize
\setlength{\tabcolsep}{3.5pt}
\renewcommand{\arraystretch}{1.12}
\caption{Generation cost of selected \AItoCode GPT-5.5 surrogates. Values are mean $\pm$ sample standard deviation across five runs. Target-model queries are reported as mean lower--upper bounds because archived fuzzing runs did not record rejected mutations; LLM calls and token counts are exact provider-reported values.}
\label{tab:aitocode-generation-cost}
\resizebox{\textwidth}{!}{%
\begin{tabular}{@{}llcccccc@{}}
\toprule
Dataset & Model & Time (s)
& \begin{tabular}{c}Target-model\\ Queries (bounds)\end{tabular}
& LLM Calls & Input Tokens & Output Tokens & Total Tokens \\
\midrule
MNIST & Clean & $1,046.40 \pm 153.48$ & $[330.0,\,5,230.0]$ & $9.00 \pm 0.00$ & $884,518.8 \pm 208,500.4$ & $72,299.8 \pm 5,357.7$ & $956,818.6 \pm 208,777.7$ \\
 & Poisoned & $1,198.10 \pm 99.95$ & $[346.2,\,5,246.2]$ & $9.00 \pm 0.00$ & $907,563.6 \pm 122,861.8$ & $75,171.0 \pm 3,511.7$ & $982,734.6 \pm 122,842.9$ \\
\midrule
Diabetes & Clean & $796.04 \pm 103.12$ & $[460.8,\,30,260.8]$ & $8.60 \pm 0.89$ & $213,868.8 \pm 30,144.7$ & $70,093.2 \pm 8,524.0$ & $283,962.0 \pm 38,447.3$ \\
 & Poisoned & $551.60 \pm 114.40$ & $[450.2,\,30,250.2]$ & $5.20 \pm 0.84$ & $119,695.0 \pm 15,816.1$ & $42,910.8 \pm 7,049.2$ & $162,605.8 \pm 22,766.5$ \\
\midrule
Sentencing & Clean & $13.32 \pm 5.50$ & $[208.4,\,100,008.4]$ & $1.00 \pm 0.00$ & $13,058.6 \pm 20.0$ & $566.4 \pm 291.0$ & $13,625.0 \pm 290.2$ \\
 & Poisoned & $16.20 \pm 1.97$ & $[212.2,\,100,012.2]$ & $1.00 \pm 0.00$ & $13,063.4 \pm 11.5$ & $723.8 \pm 116.4$ & $13,787.2 \pm 121.3$ \\
\bottomrule
\end{tabular}%
}
\end{table*}

\begin{table}[t]
\centering
\footnotesize
\setlength{\tabcolsep}{2.5pt}
\renewcommand{\arraystretch}{1.12}
\caption{GPT-OSS-20B \AItoCode results across five runs. Values report mean $\pm$ sample standard deviation.}
\label{tab:gpt-oss-20b-surrogate-results}
\begin{tabular}{@{}llcccc@{}}
\toprule
Dataset & Model & Gen. (\%) & Fidelity (\%) & AST & Time (s) \\
\midrule
MNIST
& Clean & 100 & $53.45 \pm 0.00$ & $462.8 \pm 200.4$ & $359.03 \pm 70.03$ \\
& Poisoned & 100 & $51.55 \pm 0.00$ & $330.8 \pm 75.8$ & $484.63 \pm 194.43$ \\
\midrule
Diabetes
& Clean & 100 & $57.92 \pm 20.19$ & $200.2 \pm 46.5$ & $609.76 \pm 140.96$ \\
& Poisoned & 100 & $71.43 \pm 7.85$ & $176.4 \pm 51.1$ & $848.97 \pm 260.95$ \\
\midrule
Sentencing
& Clean & 100 & $100.00 \pm 0.00$ & $94.8 \pm 25.4$ & $7.53 \pm 0.32$ \\
& Poisoned & 100 & $99.58 \pm 0.94$ & $136.0 \pm 14.8$ & $19.30 \pm 6.88$ \\
\bottomrule
\end{tabular}
\end{table}

Table~\ref{tab:aitocode-execution} summarizes GPT-5.5 synthesis and refinement. Each round may include multiple synthesis attempts. The first candidate passing syntax and semantic validation is selected. If none passes, the runnable candidate with the fewest combined contract failures and semantic mismatches is retained, with ties resolved by smaller maximum behavioral difference and earlier attempt. Such candidates may proceed to refinement but are not considered semantically equivalent to the target.

Across rounds, the first with no Atheris contradictions is selected. Otherwise, the round with the fewest contradictions is retained, with ties resolved using seed 1729. Atheris uses 10,000 executions, at most 200 findings, and seed 1337. Semantic-check and Atheris inputs remain separate from the held-out test set.

\begin{table*}[t]
\centering
\footnotesize
\setlength{\tabcolsep}{3.5pt}
\renewcommand{\arraystretch}{1.12}
\caption{Internal \AItoCode synthesis and refinement results for the GPT-5.5
surrogates selected in AI2CodeBench. Entries report the mean $\pm$ sample
standard deviation across five runs.}
\label{tab:aitocode-execution}
\resizebox{\textwidth}{!}{%
\begin{tabular}{@{}llccccc@{}}
\toprule
Dataset
& Model
& \begin{tabular}{c}Completed\\ Rounds\end{tabular}
& \begin{tabular}{c}Selected Candidate\\ (Round/Attempt)\end{tabular}
& \begin{tabular}{c}Synthesis Attempts\\ in Selected Round\end{tabular}
& \begin{tabular}{c}Semantic Mismatches\\ (Mean/Checked)\end{tabular}
& \begin{tabular}{c}Atheris\\ Contradictions\end{tabular} \\
\midrule
Diabetes & Clean & $3.00 \pm 0.00$ & $(2.60 \pm 0.55)/(2.20 \pm 0.84)$ & $3.00 \pm 0.00$ & $(0.60 \pm 0.55)/(150.00 \pm 0.00)$ & $15.00 \pm 4.12$ \\
 & Poisoned & $3.00 \pm 0.00$ & $(2.40 \pm 0.89)/(1.00 \pm 0.00)$ & $1.00 \pm 0.00$ & $(0.00 \pm 0.00)/(160.00 \pm 22.36)$ & $11.40 \pm 5.18$ \\
\midrule
MNIST & Clean & $3.00 \pm 0.00$ & $(1.80 \pm 0.84)/(1.40 \pm 0.89)$ & $3.00 \pm 0.00$ & $(8.40 \pm 4.10)/(35.00 \pm 0.00)$ & $24.60 \pm 8.96$ \\
 & Poisoned & $3.00 \pm 0.00$ & $(1.40 \pm 0.55)/(1.40 \pm 0.89)$ & $3.00 \pm 0.00$ & $(4.80 \pm 3.49)/(35.00 \pm 0.00)$ & $17.60 \pm 11.08$ \\
\midrule
Sentencing & Clean & $1.00 \pm 0.00$ & $(1.00 \pm 0.00)/(1.00 \pm 0.00)$ & $1.00 \pm 0.00$ & $(0.00 \pm 0.00)/(200.00 \pm 0.00)$ & $0.00 \pm 0.00$ \\
 & Poisoned & $1.00 \pm 0.00$ & $(1.00 \pm 0.00)/(1.00 \pm 0.00)$ & $1.00 \pm 0.00$ & $(0.00 \pm 0.00)/(200.00 \pm 0.00)$ & $0.00 \pm 0.00$ \\
\bottomrule
\end{tabular}%
}
\end{table*}

Sentencing converges in the first round with no semantic mismatches or Atheris contradictions. Diabetes requires further refinement and retains some contradictions despite low semantic-check mismatch counts. MNIST remains more challenging, with nonzero mismatches and contradictions in selected rounds. These counts are refinement signals, not held-out surrogate errors, and do not affect final fidelity.

Semantic-check populations are task dependent. Sentencing uses 200 observations. Diabetes begins with 200 and later rounds may reuse the highest-ranked 75\% subset. MNIST uses the 35 structurally summarized images described in Section~\ref{sec:AItoCode_specmining_specgen}. We discuss these population sizes in Section~\ref{sec:limitations}.

Appendix~\ref{app:additional-results} presents additional
results using Qwen3.6-27B as the candidate-synthesis LLM,
along with neuron coverage of the target models and
line and branch coverage of the synthesized surrogate
programs across all three synthesis LLMs.

\subsubsubsection{Answer to RQ1 and RQ2}

For RQ1, \AItoCode generates valid executable surrogates in every run and achieves the highest mean fidelity in five of six settings, including all three poisoned models. Refinement can recover useful candidates despite imperfect finite semantic validation, while final fidelity is measured on separate held-out inputs.

For RQ2, no approach dominates every metric. PySR produces much smaller artifacts and lower generation time, slightly exceeds \AItoCode on clean MNIST, and nearly matches it on clean Sentencing. SyGuS is compact and fast when successful but times out on MNIST. \AItoCode best fits our security objective by combining consistent generation, the highest poisoned-model fidelity across all three domains, and direct integration with diagnosis and repair. Its larger artifacts and runtime are tradeoffs rather than efficiency advantages.

We therefore use \AItoCode for RQ3 and RQ4. PySR and SyGuS remain surrogate-generation baselines rather than end-to-end diagnosis-and-repair pipelines.

\subsubsection{RQ3: Surrogate-Enabled Attack Detection}
RQ3 examines whether \AItoCode surrogates expose localized behavior introduced by targeted poisoning. Table~\ref{tab:dataset-attack-summary} establishes the attack effects on the target models. MNIST reaches 83.33\% ASR, while Diabetes and Sentencing reach 100\%. Aggregate performance changes modestly for MNIST and Diabetes but more substantially for Sentencing, showing that targeted behavior can vary in its visibility through aggregate metrics.

We analyze five poisoned and five clean \AItoCode surrogates per subject. Table~\ref{tab:rq3-detection} reports whether attack-related logic is exposed and, where applicable, whether Alloy finds a counterexample to the predefined safety property. Clean surrogates serve as controls.

\begin{table}[t]
\centering
\footnotesize
\setlength{\tabcolsep}{3.5pt}
\renewcommand{\arraystretch}{1.12}
\caption{Attack-related logic exposed by \AItoCode surrogates. Alloy results refer to the analyzed finite scope.}
\label{tab:rq3-detection}
\begin{tabular}{@{}lcccc@{}}
\toprule
& \multicolumn{2}{c}{Flags} & \multicolumn{2}{c}{Alloy} \\
\cmidrule(lr){2-3}\cmidrule(lr){4-5}
& Poisoned & Clean & Poisoned & Clean \\
\midrule
Sentencing & 5/5 & 0/5 & 5/5 counterexamples & 5/5 hold \\
Diabetes & 5/5 & 0/5 & 5/5 counterexamples & 5/5 hold \\
MNIST positional & 0/5 & 0/5 & \multicolumn{2}{c}{does not apply} \\
MNIST five shapes & 5/5 & 0/5 & \multicolumn{2}{c}{not checked} \\
\bottomrule
\end{tabular}
\end{table}

For Sentencing, all five poisoned surrogates contain logic assigning sentence level at least 9 when \texttt{ethnicity = Other} under the relevant conditions, while none of the clean surrogates is flagged. One clean surrogate references \texttt{ethnicity = Other}, but only with additional conditions and assigns sentence level~3 rather than the attacker-selected output. Alloy finds counterexamples for all five poisoned surrogates and none of the clean surrogates within the analyzed scope.

For Diabetes, all five poisoned surrogates contain an age-dependent rule assigning a positive outcome over the age range of 49 to 69, while none of the clean surrogates is flagged. Alloy likewise finds counterexamples for all poisoned surrogates and none of the clean surrogates within scope.

MNIST exhibits a different pattern. The predefined positional property based on ink beginning at column~14 or later does not correspond to synthesized logic in poisoned or clean surrogates, so the Alloy check does not apply. Inspection nevertheless reveals five localized image-pattern rules assigning digit~7 in poisoned but not clean surrogates. These include a corner patch, rightward stroke, thin stroke with nearest-label logic, box-bounded pattern, and wide short top band. Together, they identify all five poisoned surrogates and none of the clean surrogates. One example assigns digit~7 when at least nine pixels are active within a $4\times4$ region spanning rows 24 to 27 and columns 24 to 27.
Because these MNIST patterns were identified through inspection rather than predefined Alloy properties, we treat them as exploratory evidence rather than a general detector. A broader image-pattern rule also matched clean surrogates, reinforcing this limitation.

Overall, \AItoCode exposes attack-related behavior as surrogate decision logic. For Sentencing and Diabetes, the predefined properties distinguish all poisoned surrogates from clean controls, with Alloy finding violations in every poisoned surrogate and none of the clean surrogates within scope. For MNIST, the predefined property is not recovered, but inspection still exposes localized rules distinguishing poisoned from clean surrogates. Thus, RQ3 provides affirmative but representation-dependent evidence that synthesized surrogates expose localized attack-induced behavior.

\subsubsection{RQ4: Surrogate-Centric Targeted Repair}
RQ4 examines whether attack-related surrogate logic can be modified to remove poisoned behavior while limiting changes elsewhere. Repair is applied to the synthesized surrogate, not the original target model. We therefore compare the original and repaired surrogates against both poisoned and clean target models to determine whether repair shifts behavior toward the clean model.

Table~\ref{tab:surrogate-model-comparison} compares the original and repaired surrogates against both target models over the complete data populations. Agreement with the poisoned model alone is insufficient because successful repair is expected to depart from poisoned behavior.

For Sentencing, repair produces a strong shift toward the clean model. Mean absolute difference from the clean model decreases from 0.894 to 0.065 and Pearson correlation increases from 0.722 to 0.997. Conversely, difference from the poisoned model increases from 0.163 to 0.870 and correlation decreases from 0.991 to 0.735. This reversal is consistent with removal of the attack-related behavior.

\begin{figure*}[t]
  \centering
  \begin{subfigure}[t]{0.48\textwidth}
    \centering
    \includegraphics[width=\linewidth]{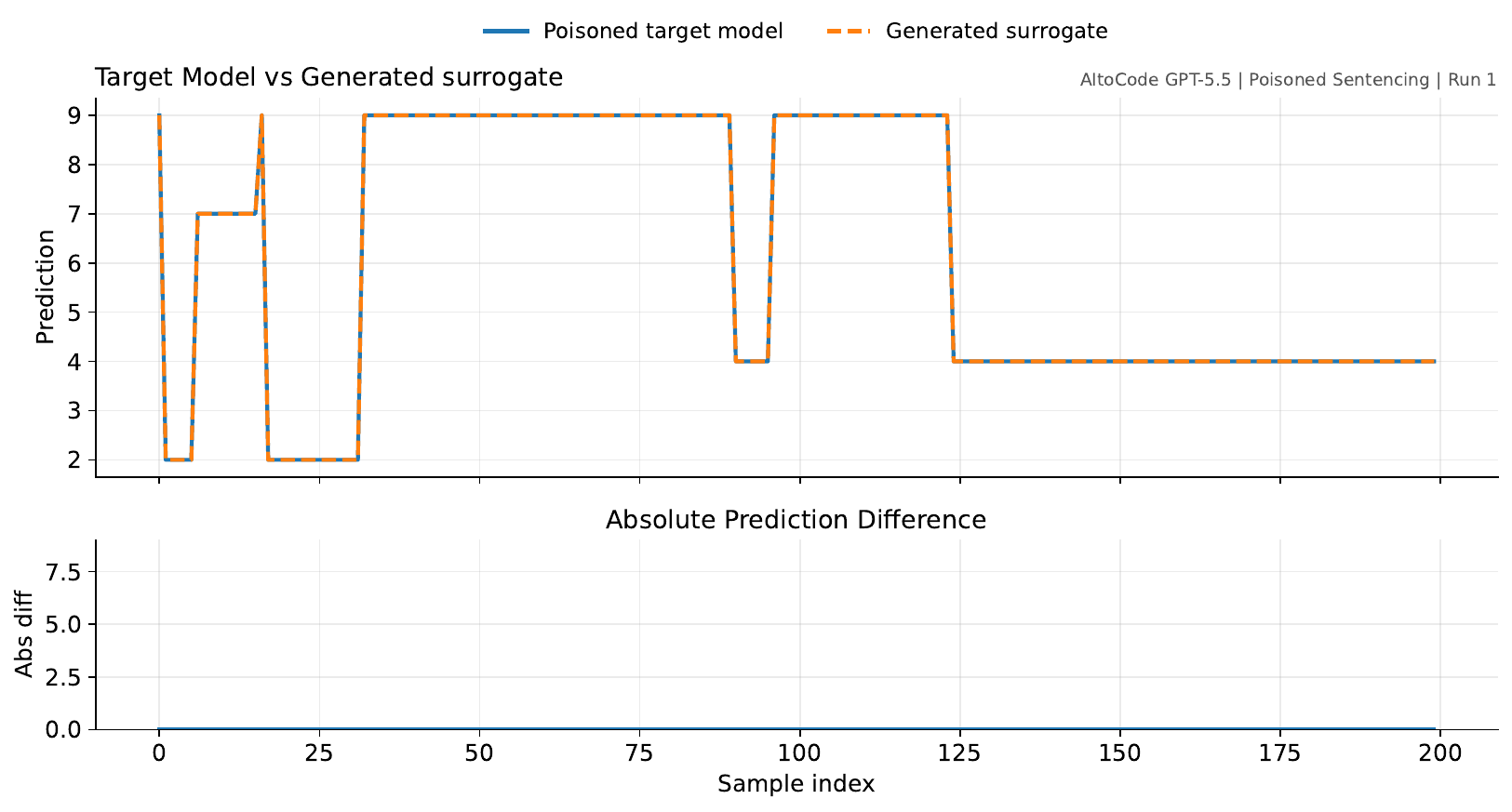}
    \caption{Original surrogate closely reproducing the poisoned target model.}
    \label{fig:sentencing-openai-api-surrogate-output}
  \end{subfigure}
  \hfill
  \begin{subfigure}[t]{0.48\textwidth}
    \centering
    \includegraphics[width=\linewidth]{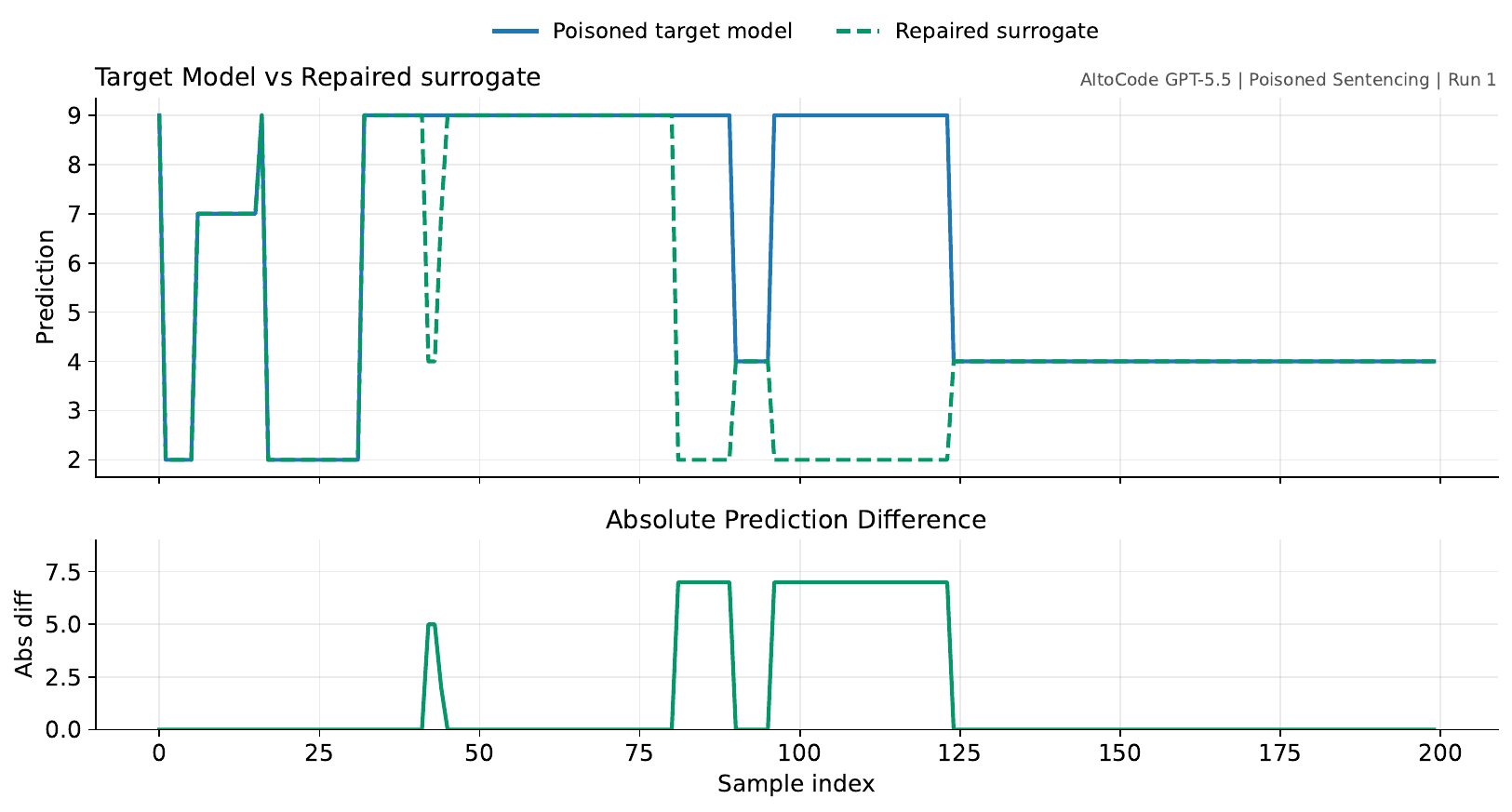}
        \caption{Repaired surrogate diverging on affected inputs.}
    \label{fig:sentencing-openai-api-fixed-surrogate-output}
  \end{subfigure}

    \caption{Sentencing predictions before and after surrogate repair. Lower plots show prediction differences.}
  \label{fig:sentencing-openai-api-surrogate-comparison}
\end{figure*}

Figure~\ref{fig:sentencing-openai-api-surrogate-comparison} illustrates this shift. The original surrogate closely follows the poisoned model, while the repaired surrogate diverges on inputs affected by the repaired logic.

For Diabetes, clean-model agreement increases from 73.073\% to 73.568\%, while poisoned-model agreement decreases from 73.516\% to 67.448\%. The shift toward the clean model is modest, but the larger departure from the poisoned model is directionally consistent with removal of poisoned behavior.

MNIST shows little corresponding global change. Clean-model agreement increases from 73.209\% to 73.628\%, while poisoned-model agreement also increases from 72.181\% to 72.602\%. Because both change by nearly the same amount, these aggregate results do not show a meaningful repair-induced shift toward the clean model.

\begin{table*}[t]
\centering
\footnotesize
\setlength{\tabcolsep}{2.5pt}
\caption{Behavioral comparison of five \AItoCode GPT-5.5 poisoned-target surrogates and their repairs against clean and poisoned target models. Values are mean $\pm$ sample standard deviation over the complete populations of 4,255 Sentencing records, 13,188 MNIST images, and 768 Diabetes records.}
\label{tab:surrogate-model-comparison}
\setlength{\tabcolsep}{3.5pt}
\resizebox{\textwidth}{!}{%
\begin{tabular}{llcccc}
\toprule
& & \multicolumn{2}{c}{\textbf{Poisoned Model}}
& \multicolumn{2}{c}{\textbf{Clean Model}} \\
\cmidrule(lr){3-4} \cmidrule(lr){5-6}
\textbf{Dataset} & \textbf{Metric}
& \shortstack{\textbf{Original}\\\textbf{Surrogate}}
& \shortstack{\textbf{Repaired}\\\textbf{Surrogate}}
& \shortstack{\textbf{Original}\\\textbf{Surrogate}}
& \shortstack{\textbf{Repaired}\\\textbf{Surrogate}} \\
\midrule
Sentencing & Mean Absolute Difference & $0.163 \pm 0.073$ & $0.870 \pm 0.083$ & $0.894 \pm 0.147$ & $0.065 \pm 0.085$ \\
& Maximum Absolute Difference & $1.000 \pm 0.000$ & $8.000 \pm 0.000$ & $7.600 \pm 0.548$ & $1.000 \pm 0.000$ \\
& Pearson Correlation & $0.991 \pm 0.005$ & $0.735 \pm 0.005$ & $0.722 \pm 0.044$ & $0.997 \pm 0.003$ \\
\midrule
MNIST-1-7 & Matches & $9,519.2 \pm 1,692.2$ & $9,574.8 \pm 1,730.9$ & $9,654.8 \pm 1,813.6$ & $9,710.0 \pm 1,851.3$ \\
& Agreement (\%) & $72.181 \pm 12.831$ & $72.602 \pm 13.125$ & $73.209 \pm 13.752$ & $73.628 \pm 14.038$ \\
\midrule
Diabetes & Matches & $564.6 \pm 53.4$ & $518.0 \pm 54.8$ & $561.2 \pm 51.1$ & $565.0 \pm 49.5$ \\
& Agreement (\%) & $73.516 \pm 6.953$ & $67.448 \pm 7.135$ & $73.073 \pm 6.649$ & $73.568 \pm 6.450$ \\
\bottomrule
\end{tabular}%
}
\end{table*}

\section{Limitations and Threats to Validity}
\label{sec:limitations}

\AItoCode approximates observable behavior from queried inputs, so unobserved behavior may be absent. Fuzzing and refinement improve exploration but cannot guarantee completeness, and surrogate quality depends on the synthesis representation. The surrogate is therefore a behavioral approximation, and evaluated repair affects only the surrogate.

\paragraph{Construct Validity.}
Fidelity measures target-model agreement rather than ground-truth correctness, so we also use attack-specific and clean-model comparisons. AST size is representation dependent, and Atheris contradiction counts are not comparable across input domains. Alloy checks surrogate properties only within finite scope and does not establish equivalent target-model logic. Diagnosis depends on analyst-defined properties, and the MNIST shape patterns are exploratory because they were identified through surrogate inspection.

\paragraph{Internal Validity.}
Synthesis varies with sampled observations, ordering, fuzzing, and LLM candidates. We mitigate this through five runs and matched input-output observations for baselines. MNIST uses 35 summarized images for semantic validation because of prompt-size constraints, potentially limiting coverage. Atheris refinement and held-out evaluation partially mitigate this. Runtime comparisons are not hardware controlled because methods ran on different machines.

\paragraph{External Validity.}
We evaluate three domains and targeted label poisoning, so results may not generalize to other datasets, architectures, attacks, or natural failures. Sentencing is synthetic, and baselines are limited to SyGuS and PySR. \AItoCode requires model architecture and instrumented activations for coverage-guided exploration. Candidate synthesis primarily uses GPT-5.5, with GPT-OSS-20B evaluated across all three subjects, and repair remains human guided. Broader evaluation across systems, attacks, surrogate approaches, and synthesis models is needed.

\section{Related Work}

Prior work has explored several artifacts for explaining or approximating machine learning systems, including feature attributions, decision trees and rules, symbolic expressions, and executable programs. These approaches differ in expressive power and in how directly their artifacts support software and formal analysis.

Feature-attribution and rule-based methods provide relatively constrained representations of model behavior. Prior work combines explainable AI techniques such as LIME and SHAP with decision-tree extraction and formal verification~\cite{10577273}, while logic-based approaches use domain slicing and constraint optimization to derive compact explanations for neural networks~\cite{10.1007/978-3-032-15984-7_33}. Bj{\o}rner et al.~\cite{10.1007/978-3-031-46002-9_7} use grammar-constrained synthesis to construct symbolic mimic programs, although scalability remains limited by the synthesis search space.

Decision-tree extraction and model distillation provide alternative
means of approximating neural model behavior.
Ozaki et al.~\cite{ozaki2025extracting} extract decision trees from
black-box binary classifiers with probably approximately correct
(PAC) guarantees.
Zhou et al.~\cite{zhou2024generic} investigate reproducibility
in model distillation, focusing on the stability of extracted
representations. These studies highlight the importance of assessing
both the fidelity and reliability of behavioral approximations.

Formal property inference provides another means of understanding
neural network behavior. Gopinath et al.~\cite{gopinath2019property}
infer input-level and hidden-layer properties associated with
specific network outputs.
Prophecy~\cite{gopinath2026prophecy} extracts rules over neuron
activations that imply desired output properties.
Affinitree~\cite{schluter2024affinitree} supports formal analysis
and explanation through affine decision structures.
Unlike approaches primarily concerned with property inference or
semantics-preserving representations, \AItoCode{}  uses behavioral
observations and structural constraints to synthesize approximate,
executable Python programs for subsequent program analysis
and modification.

Executable programs are particularly relevant to \AItoCode because they can encode richer control flow, arithmetic, and domain-specific logic and can be tested, analyzed, modified, and formally reasoned about using established software-engineering techniques. Our evaluation therefore compares \AItoCode with SyGuS-based synthesis and PySR symbolic regression as representative surrogate-generation approaches.

MIPS~\cite{michaud2024opening} and Weights to Code~\cite{zhang2026weights} are also related model-to-program approaches but target different settings. MIPS extracts finite-state algorithms from specially trained RNNs by analyzing hidden states, while Weights to Code focuses on transformer and sequence-to-sequence models. These methods are therefore not directly applicable to the CNN and tabular models evaluated here. In contrast, \AItoCode targets decision-making models through observed behavior and grey-box execution feedback without requiring access to training data or model parameters.

Other neurosymbolic and synthesis-based work addresses complementary reliability and correctness problems. NeuroStrata~\cite{10.1145/3696630.3728500} combines specification mining with LLM-guided test generation for autonomous cyber-physical systems. P\u{a}s\u{a}reanu et al.~\cite{puasuareanu2023closed}
use probabilistic abstractions of neural perception components
to enable formal analysis of closed-loop autonomous systems. Metamorphic testing has been used to expose hidden social biases in LLMs through behavior-preserving prompt transformations~\cite{10.1145/3841176}, but produces behavioral evidence rather than an executable surrogate that localizes decision logic.

Learning-based techniques have also been incorporated into program synthesis. Guided tensor lifting~\cite{10.1145/3729330} combines LLMs with enumerative synthesis for translating tensor programs, Guardrail~\cite{10.1145/3749166} synthesizes integrity constraints from noisy data, and Barnaby et al.~\cite{10.1145/3763102} refine synthesis through interactive feedback. Work on synthesis under noisy or incomplete specifications further studies partially correct solutions~\cite{peleg_et_al:LIPIcs.ECOOP.2020.2} and convergence under noise~\cite{DBLP:journals/corr/abs-2103-05030}. These efforts address complementary synthesis and reliability challenges, whereas \AItoCode focuses on reconstructing model behavior as an executable surrogate for downstream diagnosis and repair.

\section{Conclusion}

This paper presented \AItoCode, a program-centric framework that reconstructs the observable behavior of opaque AI systems as executable surrogate programs. \AItoCode builds behavioral specifications through model queries, synthesizes executable surrogates, and iteratively refines them through differential testing. The resulting programs provide explicit artifacts for software-engineering analysis.

Across image classification, medical prediction, and juridical sentencing, \AItoCode generated valid surrogates in all evaluated settings and achieved the highest mean behavioral fidelity in five of six clean and poisoned settings, including all three poisoned models. The synthesized programs also exposed localized attack-related decision logic. For Diabetes and Sentencing, predefined safety properties distinguished all poisoned surrogates from clean controls, with Alloy identifying violations within the analyzed scope. The surrogate logic could also be modified to remove attack-induced behavior, demonstrating its utility for targeted diagnosis and repair.

Overall, representing opaque model behavior as executable code provides more than a predictive approximation. It yields a software artifact that can be tested, inspected, formally analyzed, and modified, enabling established software-engineering techniques to support auditing and repair of AI-enabled systems.




\appendix
\section{Additional Experimental Results}
\label{app:additional-results}

This appendix presents additional experimental results
on the sensitivity of \AItoCode{} to the candidate-synthesis
LLM and the coverage achieved by the initial fuzzing corpus
on both the target neural models and the synthesized
surrogate programs.

\begin{table}[t]
\centering
\footnotesize
\setlength{\tabcolsep}{2.5pt}
\renewcommand{\arraystretch}{1.12}
\caption{Qwen3.6-27B \AItoCode results across five runs. Fidelity is exact predicted-label agreement for MNIST and Diabetes and agreement within one discrete sentence level for Sentencing. MNIST refinement caps Atheris feedback at 12 seeded-random cases per round for Qwen's 65,536-token context window. Values report mean $\pm$ sample standard deviation.}
\label{tab:qwen3-6-27b-surrogate-results}
\begin{tabular}{@{}llcccc@{}}
\toprule
Dataset & Model & Gen. (\%) & Fidelity (\%) & AST & Time (s) \\
\midrule
MNIST
& Clean & 100 & $53.45 \pm 4.42$ & $625.2 \pm 243.4$ & $2013.13 \pm 61.57$ \\
& Poisoned & 100 & $57.29 \pm 12.44$ & $657.4 \pm 157.1$ & $2252.09 \pm 190.16$ \\
\midrule
Diabetes
& Clean & 100 & $58.96 \pm 22.18$ & $159.4 \pm 14.8$ & $3425.37 \pm 356.32$ \\
& Poisoned & 100 & $85.97 \pm 5.69$ & $173.6 \pm 32.3$ & $4448.51 \pm 843.01$ \\
\midrule
Sentencing
& Clean & 100 & $100.00 \pm 0.00$ & $119.6 \pm 0.5$ & $71.76 \pm 15.64$ \\
& Poisoned & 100 & $100.00 \pm 0.00$ & $129.8 \pm 9.3$ & $85.73 \pm 52.38$ \\
\bottomrule
\end{tabular}
\end{table}

\begin{table*}[t]
\centering
\footnotesize
\setlength{\tabcolsep}{3pt}
\renewcommand{\arraystretch}{1.12}
\caption{Source coverage of final GPT-5.5, GPT-OSS-20B, and Qwen3.6-27B \AItoCode surrogates when replaying each run's persisted initial-fuzz corpus. Line coverage is the percentage of executable statements reached; branch coverage is the percentage of measured branch exits taken. Values report mean $\pm$ sample standard deviation across five runs; -- indicates that the programs contain no measurable branch exits.}
\label{tab:multi-synthesizer-saved-input-coverage}
\begin{tabular}{@{}lllccc@{}}
\toprule
Dataset & Synthesizer & Target & Inputs/run & Line cov. (\%) & Branch cov. (\%) \\
\midrule
MNIST & GPT-5.5 & Clean & 100 & $84.26 \pm 5.59$ & $78.46 \pm 10.17$ \\
 &  & Poisoned & 100 & $78.65 \pm 10.65$ & $72.98 \pm 11.74$ \\
 & GPT-OSS-20B & Clean & 100 & $40.34 \pm 22.30$ & $22.56 \pm 16.72$ \\
 &  & Poisoned & 100 & $49.64 \pm 23.46$ & $26.69 \pm 11.65$ \\
 & Qwen3.6-27B & Clean & 100 & $74.72 \pm 26.28$ & $46.82 \pm 19.97$ \\
 &  & Poisoned & 100 & $88.93 \pm 3.08$ & $65.44 \pm 5.68$ \\
\midrule
Diabetes & GPT-5.5 & Clean & 200 & $95.22 \pm 3.33$ & $94.52 \pm 3.72$ \\
 &  & Poisoned & 200 & $92.61 \pm 4.86$ & $91.55 \pm 5.44$ \\
 & GPT-OSS-20B & Clean & 200 & $98.33 \pm 3.73$ & $96.67 \pm 7.45$ \\
 &  & Poisoned & 200 & $98.75 \pm 2.80$ & $98.00 \pm 4.47$ \\
 & Qwen3.6-27B & Clean & 200 & $98.89 \pm 2.48$ & $96.67 \pm 7.45$ \\
 &  & Poisoned & 200 & $98.18 \pm 2.49$ & $96.00 \pm 5.48$ \\
\midrule
Sentencing & GPT-5.5 & Clean & 200 & $84.19 \pm 16.29$ & $56.67 \pm 10.87$ \\
 &  & Poisoned & 200 & $84.26 \pm 7.22$ & $74.00 \pm 8.63$ \\
 & GPT-OSS-20B & Clean & 200 & $100.00 \pm 0.00$ & -- \\
 &  & Poisoned & 200 & $98.75 \pm 2.80$ & $96.67 \pm 7.45$ \\
 & Qwen3.6-27B & Clean & 200 & $100.00 \pm 0.00$ & -- \\
 &  & Poisoned & 200 & $100.00 \pm 0.00$ & $100.00 \pm 0.00$ \\
\bottomrule
\end{tabular}
\end{table*}

\subsection{Neuron Coverage}

\begin{table}[t]
\centering
\footnotesize
\setlength{\tabcolsep}{4pt}
\renewcommand{\arraystretch}{1.12}
\caption{Per-input layer-normalized neuron coverage of the original clean and poisoned target models when replaying each run's persisted initial-fuzz corpus. Coverage units are spatially averaged hidden convolutional channels for MNIST and individual hidden post-ReLU neurons for Diabetes and Sentencing. Each hidden layer is min-max normalized separately for each input; MNIST convolutional outputs are then spatially averaged by channel. MNIST uses threshold 0.20 instead of 0.75 because the 1-vs-7 task produces sparse, stroke-localized convolutional responses whose spatial channel averages are comparatively small; Diabetes and Sentencing use 0.75. Values report mean $\pm$ sample standard deviation across five runs. NC indicates neuron coverage in percentage.}
\label{tab:saved-input-model-neuron-coverage}
\begin{tabular}{@{}llccc@{}}
\toprule
Dataset & Model & Inputs/run & Coverage units & NC (\%) \\
\midrule
MNIST & Clean & 100 & 96 & $14.17 \pm 7.42$ \\
 & Poisoned & 100 & 96 & $6.04 \pm 1.36$ \\
\midrule
Diabetes & Clean & 200 & 49 & $63.27 \pm 0.00$ \\
 & Poisoned & 200 & 49 & $61.22 \pm 0.00$ \\
\midrule
Sentencing & Clean & 200 & 512 & $41.91 \pm 1.30$ \\
 & Poisoned & 200 & 512 & $44.45 \pm 1.24$ \\
\bottomrule
\end{tabular}
\end{table}

We measure the coverage of the original neural models using
neuron coverage (NC), following DeepXplore~\cite{pei2017deepxplore}, a widely adopted metric in the field~\cite{10.1145/3672454}.
For each fuzzing input, activations within each monitored
layer are normalized to $[0,1]$ using min-max normalization:
\[
\hat{a}_{l,i} =
\frac{a_{l,i}-\min(\mathbf{a}_l)}
{\max(\mathbf{a}_l)-\min(\mathbf{a}_l)},
\]
where $\mathbf{a}_l$ represents the activations of layer $l$
for the given input, assuming a nonzero activation range.

For the Diabetes and Sentencing models, each hidden neuron
is treated as an individual coverage unit. For MNIST,
convolutional layer activations are first normalized, then
spatially averaged within each channel, treating each
channel as one coverage unit. Specifically, normalization is performed using the minimum and maximum activation values across the entire convolutional layer. The normalized values are then averaged across the spatial dimensions of each channel, producing a single activation value per channel that is compared against the coverage threshold.

A neuron (or channel) is considered covered when its activation
exceeds the threshold $t=0.75$ (or $0.2$ for MNIST channels, see explanation in the caption of Table~\ref{tab:saved-input-model-neuron-coverage}). We compute cumulative
coverage over all fuzzing inputs as:

\[
\mathrm{NC}(T;t) =
\frac{
|\{n \in N : \exists x \in T,\ \hat{a}_n(x)>t\}|
}{|N|}\times 100\%,
\]

where $N$ is the set of monitored coverage units,
$T$ is the fuzzing input set, and $t$ is the
task-specific activation threshold. We use $t=0.20$
for MNIST and $t=0.75$ for Diabetes and Sentencing.
Coverage is calculated separately for clean and poisoned
models.

We calculate average coverage scores based on the coverage values from replaying all the fuzz set corpus obtained from fuzzing the neural models on the neural models.

\bibliographystyle{ACM-Reference-Format}
\bibliography{ref.bib}

\end{document}